\documentclass[10pt,aps,prx,twocolumn,superscriptaddress,longbibliography,nofootinbib]{revtex4-2}
\usepackage[T1]{fontenc}
\usepackage{amsmath,amssymb,mathtools,microtype,graphicx}
\usepackage{tikz}
\usetikzlibrary{arrows.meta,positioning}
\usepackage[hidelinks]{hyperref}
\usepackage{placeins}
\usepackage{orcidlink}
\graphicspath{{../figures/}}
\begin{document}
	\title{Engineering Bright Nonclassical Steady States through Occupation-Selective Transport}
	
	\author{L. N. Ferreira~\orcidlink{0009-0005-8306-1478}}
	\affiliation{Departamento de Física, Universidade Estadual de Ponta Grossa 84030-900 Ponta Grossa, Paraná, Brazil}
	
	\author{D. Z. Rossatto~\orcidlink{0000-0001-9432-1603}}
	\affiliation{Universidade Estadual Paulista (UNESP), Instituto de Ciências e Engenharia, 18409-010 Itapeva, São Paulo, Brazil}
	
	\author{A. S. M. de Castro~\orcidlink{0000-0002-1521-9342}}
	\affiliation{Departamento de Física, Universidade Estadual de Ponta Grossa 84030-900 Ponta Grossa, Paraná, Brazil}
	
	\author{Celso J. Villas-Boas~\orcidlink{0000-0001-5622-786X}}
	\affiliation{Departamento de Física, Universidade Federal de São Carlos, Rodovia Washington Luís, km 235 - SP-310, 13565-905 São Carlos, SP, Brazi}
	
	\author{G. D. de Moraes Neto~\orcidlink{0000-0003-4273-8380}}
	\email{gentil.neto@hibiuh.edu.cn}
	\affiliation{Department of Fundamental Sciences, Hainan Bielefeld University of Applied Sciences, Danzhou, Hainan 578101, China}
	
\begin{abstract}
Maintaining a bright quantum field through continuous excitation and dissipation requires controlling the fluctuations introduced by the very processes that sustain it. We develop a theory of occupation-selective dissipative transport that separates the physical mechanisms responsible for number squeezing and localization in Fock space. While occupation-dependent pair injection can suppress number fluctuations, the concentration of population around a prescribed occupation depends crucially on the pathways through which depleted population returns. Engineering these pathways accelerates the formation of nonclassical states, while shaping the global gain profile enables strongly number-squeezed stationary fields containing several hundred photons. The resulting photon statistics provide resources for entanglement between coupled oscillators and enhanced quantum sensing. A microscopic Josephson model reveals how the competition between dissipative transitions determines whether these resources survive. Our results establish a connection between the global structure of dissipative transport and the quantum properties of continuously maintained bosonic fields, providing a framework for engineering bright nonclassical states beyond the stabilization of individual Fock levels.
\end{abstract}
\maketitle
	
\section{Introduction}\label{sec:introduction}

Photon loss makes highly excited number states increasingly short-lived. Maintaining a bright field with suppressed number fluctuations therefore presents a different challenge from preparing a nonclassical state: the photons lost to the environment must be replenished without destroying the statistics that make the field nonclassical. In optical loss estimation, fluctuations in the incident photon number obscure those generated by the sample~\cite{Adesso2009Loss}. Highly excited nonclassical states also provide resources for displacement sensing~\cite{Deng2024LargeFock} and, when prepared in collective modes, for entanglement between physical oscillators~\cite{MoraesNeto2014Networks}.

Coherent control has made individual Fock states accessible in superconducting resonators and trapped ions~\cite{Hofheinz2008Fock,McCormick2019}. Conditional preparation has also been proposed~\cite{Uria2020}, and programmable number filtering has reached one hundred photons in a microwave cavity~\cite{Deng2024LargeFock}. Nondemolition encoding and amplitude amplification offer a route to higher heralding probabilities~\cite{Santos2026LargeFock}, while Kerr-based coherent control provides a route to large Fock states~\cite{Li2026MacroscopicFock}. Coherent focusing in Fock space has produced narrow photon-number distributions with mean occupations up to 500 and enabled enhanced displacement sensing \cite{Hua2026Confocal}. Under ordinary loss, however, the departure rate from a Fock state grows linearly with its occupation. Active feedback can replace the lost photons~\cite{Sayrin2011Feedback}, whereas autonomous stabilization requires the dissipative dynamics themselves to restore the desired photon statistics.

Engineered dissipation can confine population by selecting the transitions between quantum states \cite{Poyatos1996,Verstraete2009,Leghtas2015}. Frequency-selective atomic reservoirs can sustain Wigner-negative mixtures within chosen occupation intervals~\cite{Prado2014AtomicReservoir}, while Josephson-mediated transitions and interference between gain and loss amplitudes provide routes to Fock and cat states~\cite{Souquet2016,Rojkov2026}. Confinement to a single level, however, is not necessary for suppressing number fluctuations below the coherent-state value at the same mean occupation. Strong stationary energy squeezing has been demonstrated in a mechanical oscillator with a mean occupation of 43 \cite{Ma2021EnergySqueezing}, and the occupation dependence of nonlinear gain and loss can likewise suppress fluctuations in bright optical fields~\cite{Nguyen2023NonlinearGain,Pontula2025NonlinearLoss}. Nonlinear radiation loss can favor large photonic Fock states \cite{Rivera2023NonlinearBIC}, while number-selective gain in the deep-strong-coupling regime can stabilize highly occupied quasiparticle states~\cite{Rivera2023FockLaser}.

\begin{figure}[t]
		\centering
		\includegraphics[width=\columnwidth]{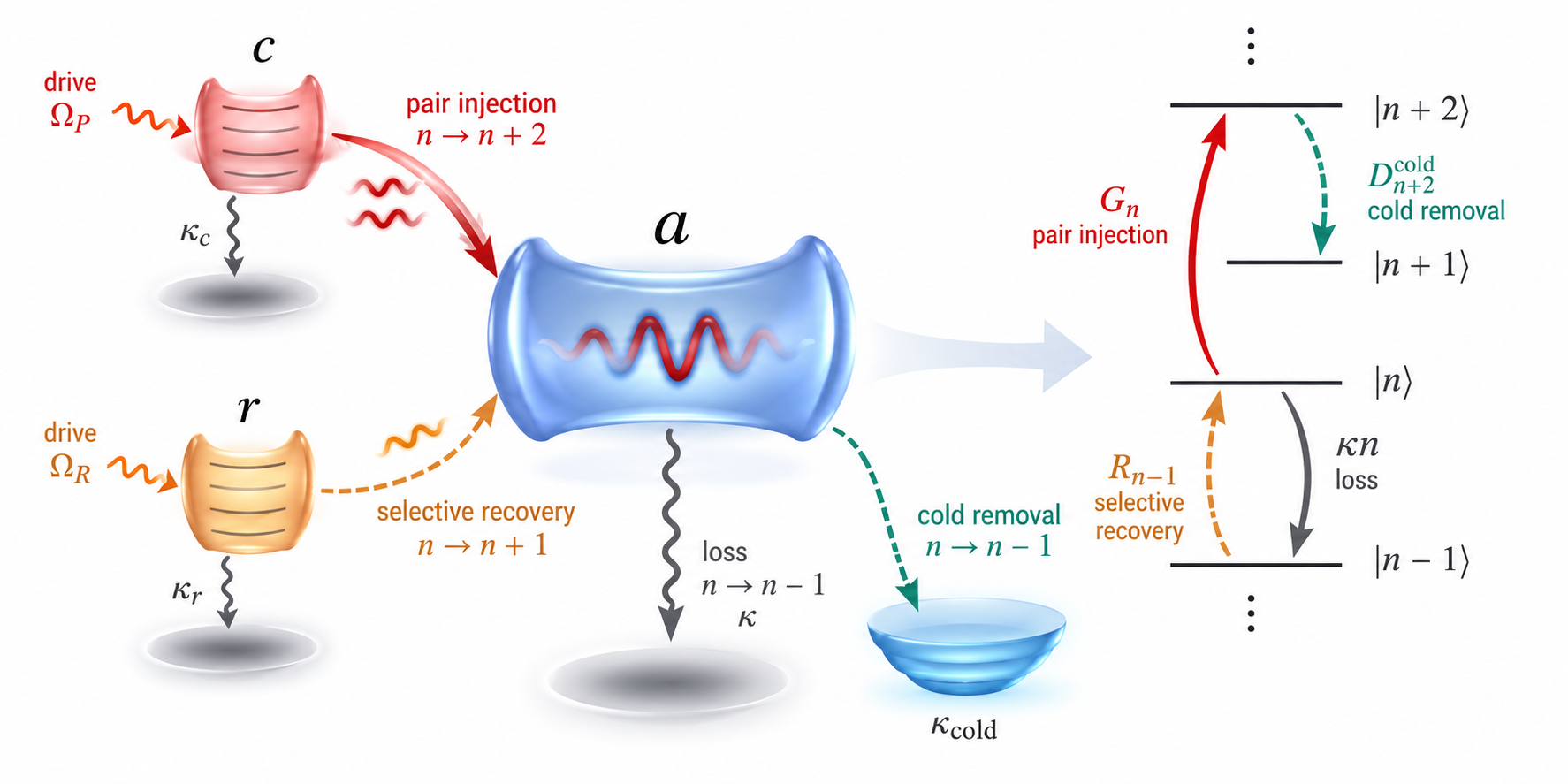}
		\caption{Occupation-selective transport in a driven storage oscillator $a$. The lossy auxiliary $c$ mediates pair injection $n\to n+2$ at rate $G_n$, while natural photon loss occurs at rate $\kappa n$. Selective recovery through auxiliary $r$ restores population from $n-1$ to $n$ at rate $R_{n-1}$; cold removal takes population from $n+2$ to $n+1$ at rate $D_{n+2}^{\rm cold}$. The angular drive frequencies are $\Omega_P$ and $\Omega_R$, the auxiliary decay rates are $\kappa_c$ and $\kappa_r$, and $\kappa_{\rm cold}$ sets the strength of cold removal. Solid arrows show pair injection and natural loss; dashed arrows identify the additional recovery and removal channels.}
		\label{fig:conceptual_transport}
	\end{figure}

The effectiveness of autonomous stabilization depends not only on the rate at which population leaves a desired state, but also on the routes by which it returns. Cascaded photon addition can restore population after successive losses~\cite{Li2024,Liu2026AJCCascade}, and successive raising transitions driven by incoherently pumped qubits can sustain nonclassical fields~\cite{Li2026PhotonClimbing}. A related approach combines direct loading from vacuum with local replenishment and describes the resulting stationary currents in Fock space~\cite{Liu2026FockCurrents}. Here, instead, pairs are injected throughout the number ladder (Fig.~\ref{fig:conceptual_transport}). Each injection event introduces a larger number change than ordinary loss and can carry population past a prescribed level even when injection out of that level is blocked. The challenge is thus to control the fluctuations generated by these jumps as well as the pathways through which population moves between occupations.

We show that the occupation dependence of pair injection provides a restoring drift that, together with ordinary loss, can sustain a bright number-squeezed stationary field without targeting any individual Fock state. The exact current and fluctuation relations reveal why localization requires additional control: suppressing transitions out of a target is insufficient if population that leaves it returns slowly. Selective single-photon recovery and removal supply this control. Distributing a fixed summed effective recovery coefficient among four neighboring transitions reduces the mean excursion time by a factor of three for a target of forty photons, increasing its stationary population from about $71\%$ to $89\%$. The improvement follows from faster return rather than a substantial increase in the residence time at the target.

This distinction between local restoration and transport across the entire ladder becomes particularly important at high occupation. Gain beyond a nominal target can sustain a distant stationary band with strongly suppressed number fluctuations. In the effective rate model, such bands can contain more than four hundred photons, while suppressing the gain at higher occupations allows localization around prescribed targets above one hundred photons. The occupation at which population redistributes between bands and the associated increase in number fluctuations depend on the relative strengths and occupation dependence of the gain, recovery, and removal processes. For fixed effective rates, the population dynamics are independent of the number-diagonal storage Hamiltonian, so these mechanisms are not specific to a Josephson nonlinearity.

The distinction between number squeezing and localization also matters when the field is used as a quantum resource. Collective number squeezing can certify entanglement between coupled oscillators when the orthogonal mode is independently prepared in vacuum, but the amount of entanglement and the information available for loss estimation depend on the complete photon-number distribution. Selected stationary fields outperform equally bright optimized pure single-mode Gaussian probes in loss-estimation information per preparation. Josephson-mediated conversion provides a microscopic route to the occupation-dependent source and illustrates why preserving a nonclassical stationary distribution need not preserve this sensing advantage.

\section{Reservoir engineering and the physical setting}\label{sec:reservoir_foundations}

The driven conversion in Fig.~\ref{fig:conceptual_transport} creates two photons in a storage oscillator $a$ while exciting a lossy auxiliary $c$. Relaxation of $c$ resets the auxiliary, allowing the source to replenish photons lost from the storage mode. To concentrate population around a chosen occupation, a second driven auxiliary $r$ adds single photons below it, while a cold reservoir preferentially removes photons above it. The pair source and ordinary photon loss alone constitute the minimal model.

The use of a rapidly relaxing auxiliary allows the storage transition to be engineered through its interaction Hamiltonian~\cite{Poyatos1996,Verstraete2009,Harrington2022EngineeredDissipation}. A driven mechanical auxiliary, for example, can control the damping and amplification of microwave light~\cite{Toth2017MechanicalReservoir}. Consider an auxiliary mode $d$ coupled to the storage oscillator through $H_{\rm int}/\hbar=g\hat O d^\dagger+g^*\hat O^\dagger d$, where $g$ is an angular-frequency coupling and $\hat O$ acts on the storage mode. When the auxiliary decay rate $\kappa_d$ is large compared with the coherent coupling frequencies throughout the populated occupation range and the auxiliary relaxes to vacuum, its elimination on resonance gives the contribution $(4|g|^2/\kappa_d)\mathcal D[\hat O]\rho$ to the storage master equation~\cite{Reiter2012}, where $\rho$ is the storage-mode density operator and
\begin{equation*}
		\mathcal D[\hat O]\rho=\hat O\rho \hat O^\dagger-
		\tfrac12\{\hat O^\dagger \hat O,\rho\}.
\end{equation*}

Reservoir engineering often exploits the states annihilated by $\hat O$. Ordinary cooling selects the vacuum ($\hat O=a$); changing the operator can instead select a squeezed state~\cite{Kienzler2015Science} or a cat-state manifold ($\hat O=a^2-\alpha^2$, with coherent amplitudes $\pm\alpha$)~\cite{Leghtas2015}. Nonlinear interference between gain and loss amplitudes provides another means of stabilizing cat-state manifolds~\cite{Rojkov2026}. Confinement of cat states can also be achieved by coherent two-photon driving in a Kerr oscillator~\cite{Puri2017,Grimm2020}. Here ordinary loss and pair injection continue to act at stationarity. The stationary distribution is maintained by probability flowing between occupations rather than by a state that is dark to all channels.

For localization, it matters which transitions remain available when the source is suppressed at a selected occupation. A pair injected from the level immediately below the target reaches the level above it without populating the target itself. Single-photon recovery and removal connect the even and odd subsequences of the pair source, allowing population to return from either side. Number-selective Raman and circuit-QED interactions can address individual links of the ladder~\cite{Santos2001Selective,Holland2015}. Number-dependent phase gates and Hamiltonian engineering provide coherent control of Fock-state phases and energies, respectively~\cite{Heeres2015,Wang2021PND}. Restricting couplings to selected occupation intervals offers complementary control~\cite{Rossetti2014Slicing,Rosado2015Sliced,MoraesNeto2019,Souquet2016,Prado2014AtomicReservoir}. Cascaded photon addition uses this selectivity to replenish population after successive losses~\cite{Li2024}.

Engineered dissipation can establish stationary entanglement in coupled systems by cooling Bogoliubov modes~\cite{WangClerk2013,WoolleyClerk2014} or selectively preparing collective normal modes~\cite{MoraesNeto2014Networks,MoraesNeto2022OptomechNetworks}. Atomic reservoirs can also prepare entangled fields through cooling of squeezed collective modes~\cite{Pielawa2007AtomicEPR}. Selectively stabilizing a nonclassical normal mode while cooling the other provides a route to entanglement between the physical oscillators~\cite{MoraesNeto2014Networks}.

\subsection{Pair injection, photon loss, and selective control}

Transition selectivity has two physical origins. Taking the storage Hamiltonian to be number diagonal, with Fock eigenstates $|n\rangle$ and energies $E_n$, we have
\begin{equation}\label{eq:secII_storage}
		H_{\mathrm s}=\sum_{n\ge0}E_n|n\rangle\langle n|,\qquad
		\omega_n=\frac{E_{n+1}-E_n}{\hbar}.
\end{equation}
The corresponding pair-transition angular frequency is $(E_{n+2}-E_n)/\hbar$. When these gaps vary along the ladder, the frequency and bandwidth of a reservoir determine which transitions it addresses. The coupling matrix elements provide a separate means of selectivity: they can vary strongly with occupation even for an almost harmonic storage spectrum. The occupation dependence of gain or loss can therefore be controlled through the spectrum, the coupling, or both~\cite{Nguyen2023NonlinearGain,Rivera2023NonlinearBIC,Pontula2025NonlinearLoss,Rivera2023FockLaser}. We exploit this distinction by shaping the pair-source matrix elements and using the recovery and cold-removal spectra to select the one-photon return transitions. Frequency-shaped reservoirs in nonlinear photonic systems provide routes to energy-selective refilling~\cite{Lebreuilly2017,Ma2019}, while parametrically driven dissipation allows the damping of a cavity mode to be tuned~\cite{Maurya2024DrivenDissipation}.

A representative realization uses the driven storage--auxiliary Hamiltonian $H_{\mathrm{S+A}}(t)=H_{\mathrm s}+\hbar\omega_c c^\dagger c+\hbar\omega_r r^\dagger r+H_{\rm src}(t)$, where $\omega_c$ and $\omega_r$ are the free auxiliary angular frequencies. Its interaction is
\begin{equation}\label{eq:secII_source}
		\begin{aligned}
			\frac{H_{\rm src}(t)}{\hbar}={}&\sum_{n\ge0}\Big[
			\lambda_n e^{-i\Omega_Pt}|n+2\rangle\langle n|
			\frac{(c^\dagger)^2}{\sqrt2}+\mathrm{H.c.}\Big]\\
			&+\sum_{n\ge0}\Big[
			\xi_n e^{-i\Omega_Rt}|n+1\rangle\langle n|r^\dagger
			+\mathrm{H.c.}\Big].
		\end{aligned}
\end{equation}
Here $\Omega_P$ and $\Omega_R$ are the angular drive frequencies, and $\lambda_n$ and $\xi_n$ are occupation-dependent coupling amplitudes in angular-frequency units. The pair conversion creates two storage photons and two auxiliary excitations, with $(c^\dagger)^2/\sqrt2$ mapping the auxiliary vacuum to the normalized state $|2\rangle_c$. This even-parity process arises from the Josephson interaction in Sec.~\ref{sec:josephson_source}; other realizations may use a different auxiliary transition. The recovery term creates one storage photon and one excitation of $r$. The minimal model omits the recovery interaction and the free $r$ term.

The resulting rates depend on the detuning of each conversion as well as on its matrix element. Narrowing the auxiliary response can suppress unwanted conversions, but it can also weaken the loading steps far from resonance. Appendix~\ref{app:auxiliary_rate_bridge} relates the microscopic amplitudes to the effective rates.


\section{Occupation-selective dissipative transport}\label{sec:occupation_transport}
	
\subsection{Population flow on the number ladder}\label{sec:III_generator}
	
The rates of injection and loss determine not only how many photons	the field contains but also how probability is distributed among the Fock levels. We denote the three rates of transport along the number ladder by $G_n$ for pair injection
($n\to n+2$), $R_n$ for single-photon recovery ($n\to n+1$), and $D_n$ for photon removal ($n\to n-1$), including natural loss and any additional cooling. We write $D_n=\kappa n+D_n^{\rm cold}$, where $\kappa$ is the natural single-photon loss coefficient and $D_n^{\rm cold}$ is the additional removal rate. The minimal model has $R_n=D_n^{\rm cold}=0$. One number-resolved Lindblad realization of these rates is
\begin{equation}\label{eq:secIII_generator}
		\begin{aligned}
			\dot\rho={}&-\frac{i}{\hbar}[H_{\rm s},\rho]\\
			&+\sum_{n\geq0}G_n\,\mathcal D[|n+2\rangle\langle n|]\rho\\
			&+\sum_{n\geq0}R_n\,\mathcal D[|n+1\rangle\langle n|]\rho\\
			&+\sum_{n\geq1}D_n\,\mathcal D[|n-1\rangle\langle n|]\rho.
		\end{aligned}
\end{equation}
Ordinary photon loss is usually described by $\kappa\mathcal D[a]\rho$. For the pair source, the dissipator of the composite operator $\sum_n\sqrt{G_n}|n+2\rangle\langle n|$ is another possible realization. Both choices give the same population terms as the corresponding number-resolved jumps in Eq.~\eqref{eq:secIII_generator}, although they can act differently on coherences. The rates may be obtained from a driven auxiliary or prescribed directly in the effective model.

The diagonal storage Hamiltonian and fixed-step jumps leave diagonal states diagonal. In particular, for the phase-averaged coherent inputs used in Sec.~\ref{sec:IV_preparation}, the state is fully specified by $\rho(t)=\sum_n p_n(t)|n\rangle\langle n|$. Even for an initial state with coherences, the populations $p_n(t)=\langle n|\rho(t)|n\rangle$ evolve independently under Eq.~\eqref{eq:secIII_generator}:
\begin{equation}
		\label{eq:secIII_population}
		\begin{split}
			\dot p_n={}&G_{n-2}p_{n-2}+R_{n-1}p_{n-1}+D_{n+1}p_{n+1}\\
			&-(G_n+R_n+D_n)p_n ,
		\end{split}
\end{equation}
Transitions outside the ladder are absent. The populations thus obey a continuous-time Markov process, independent of the number-diagonal storage Hamiltonian at fixed rates. A finite irreducible ladder has a	unique stationary distribution; on an unbounded ladder we require a	normalizable stationary solution. We denote the occupation-valued random variable by $N$, with $\Pr(N=n)=p_n$ and $\langle f(N)\rangle=\sum_n p_n f(n)$.

An upward pair transition followed by two single-photon losses forms a cycle, so the individual transitions need not satisfy detailed balance. At stationarity, however, the total probability of occupying	levels from zero to $n$ is constant. Summing	Eq.~\eqref{eq:secIII_population} over these levels gives
\begin{equation}
		\label{eq:secIII_cut}
		D_{n+1}p^{\rm ss}_{n+1}
		=(G_n+R_n)p^{\rm ss}_n+G_{n-1}p^{\rm ss}_{n-1}.
	\end{equation}
The downward current from $n+1$ balances the upward currents across the cut: recovery from $n$ and pair injection from $n$ and $n-1$ (when these transitions exist). Pair injection thus couples the stationary population at $n+1$ to two preceding levels, giving a two-step recurrence when $D_{n+1}>0$. The net current across the cut vanishes even when probability circulates around individual cycles. Current balance also governs stabilization by a selected vacuum-to-upper-level transition and a local capture transition~\cite{Liu2026FockCurrents}; the recurrence here reflects pair injection distributed throughout the ladder. The recovery spectrum determines how readily population can climb back toward the target after a photon is lost. A tone driving the storage transition $|j\rangle\to|j+1\rangle$ while exciting the auxiliary $r$ has angular frequency $\Omega_{R,j}=\omega_r+\omega_j$, where $\omega_j=(E_{j+1}-E_j)/\hbar$. Its detuning from the conversion starting at $n$ is $\omega_j-\omega_n$. When the auxiliary resets rapidly and distinct driven pathways contribute incoherently, their rates add. We model each tone by a Lorentzian response, with the single-photon rate factor $n+1$ arising from $|\langle n+1|a^\dagger|n\rangle|^2$:	
\begin{equation}\label{eq:distributed_recovery}
	\frac{R_n}{\gamma_0}=\frac{n+1}{M}\sum_{j\in\mathcal J}
	\frac{c_j}{1+[(\nu_n-\nu_j)/\delta_\nu]^2}.
\end{equation}
Here $\nu_n=\omega_n/(2\pi)=(E_{n+1}-E_n)/h$ is the cyclic transition frequency, $\delta_\nu$ is the Lorentzian half-width in the same units, $\gamma_0$ is a reference rate, and $M>0$ is the desired occupation. Each index $j$ in the set $\mathcal J$ identifies a tone with nonnegative dimensionless coefficient $c_j$. The prefactor $(n+1)/M$ normalizes the squared single-photon matrix element at the	principal recovery transition $M-1\to M$. For a single tone, $\mathcal J=\{M-1\}$ and $R_{M-1}=\gamma_0 c_{M-1}$. A narrow tone can replenish population immediately below $M$ while leaving more distant return steps weak. Adding tones can strengthen selected steps; broadening a tone also strengthens off-resonant steps, including those above the target. These controls determine the recovery profile in Eq.~\eqref{eq:distributed_recovery}, while the population and current equations apply to general occupation-dependent rates.

For the targeted family, cold removal acts in the opposite direction: $D_n^{\rm cold}=\kappa_{\rm cold}n\mathcal C(\nu_{n-1})$ for $n\geq1$, with $D_0^{\rm cold}=0$. The dimensionless spectral response $\mathcal C$ selects downward transitions by frequency, and $\kappa_{\rm cold}$ sets the loss coefficient. The numerical examples use $\kappa_{\rm cold}=10\gamma_0/M$ and the response specified in Appendix~\ref{app:e8_rate_profiles}. Appendix~\ref{app:auxiliary_rate_bridge} derives the auxiliary response and gives the conditions for adding rates.

\subsection{Brightness and fluctuations from exact balances}\label{sec:III_noise}
	
A stationary mean occupation requires the photon supply to balance removal, but this alone does not imply reduced number fluctuations. Weighting Eq.~\eqref{eq:secIII_population} by $n$ gives the exact balance for the mean:
\begin{equation}
		\label{eq:secIII_mean}
		\frac{d\bar n}{dt}=\big\langle 2G_N+R_N-D_N\big\rangle,
		\qquad \bar n\equiv\langle N\rangle.
\end{equation}
A stationary state therefore satisfies $\langle2G_N+R_N\rangle_{\rm ss}=\langle D_N\rangle_{\rm ss}$. With ordinary loss, the natural removal flux grows as $\kappa\bar n$; maintaining greater brightness requires a correspondingly larger photon supply.
	
The fluctuation balance depends on the size of each jump as well as its rate. At occupation $n$, the mean occupation drift and the instantaneous second jump moment are
\begin{equation}\label{eq:secIII_drift_noise}
		A(n)=2G_n+R_n-D_n,\qquad
		B(n)=4G_n+R_n+D_n.
\end{equation}
Pair injection contributes twice its rate to the mean drift but four times its rate to the second jump moment. The latter measures the mean squared occupation change per unit time. For stationary states with finite moments and convergent rate-weighted averages, the moment equations give exactly, without a diffusion approximation, 
\begin{equation}\label{eq:secIII_covariance}
		\langle A(N)\rangle_{\rm ss}=0,\qquad
		2\operatorname{Cov}_{\rm ss}[N,A(N)]+\langle B(N)\rangle_{\rm ss}=0.
\end{equation}
Every allowed jump contributes positively to $B(n)$, so a stationary field with nonzero jump rates requires a negative covariance between occupation and drift. A drift that decreases across the populated	region provides this restoring response: excess photons tend to be removed, while a deficit favors net injection. The more rapidly the drift changes with occupation, the smaller the fluctuations needed to balance a given jump-noise contribution, provided the distribution is concentrated where the restoring slope applies. We quantify the suppression by the Fano factor $F=\operatorname{Var}(N)/\bar n$. A coherent field of mean occupation	$\bar n$ has variance $\bar n$; $F<1$ signifies photon-number squeezing
below the shot-noise level and excludes a classical mixture of coherent states. The noise relative to shot noise is $10\log_{10}F$ in decibels, so a squeezed state has a noise reduction of $-10\log_{10}F$ dB. For rates varying smoothly near a stable stationary peak, Appendix~\ref{app:smooth_largeM} relates $F$ to the restoring slope and the second jump moment. The distinction between restoring drift and jump noise is particularly clear for occupation-independent pair injection. With $G_n=g$, no recovery, and ordinary loss $D_n=\kappa n$, the moment balances give
\begin{equation*}
		\bar n_{\rm ss}=\frac{2g}{\kappa},\qquad
		\operatorname{Var}_{\rm ss}(N)=\frac{3g}{\kappa},\qquad
		F=\frac32.
\end{equation*}
Increasing $g$ makes the field brighter but leaves its relative number fluctuations unchanged. In this case the drift slope is set solely by ordinary loss. A gain that decreases with occupation can reinforce that restoring drift and suppress fluctuations below the shot-noise level.

\subsection{Loading, retention and return to a bright region}\label{sec:III_access}
	
A bright stationary state need not concentrate on a single Fock level. To discuss retention and recovery for broad as well as localized states, choose a finite occupation interval $\mathcal B$ surrounding the operating region. Its stationary probability is $P_{\mathcal B}=\sum_{n\in\mathcal B}p_n^{\rm ss}$. The total stationary rate of departures from this interval is
\begin{equation*}
		J_{\rm out}(\mathcal B)=\sum_{n\in\mathcal B}p_n^{\rm ss}
		\sum_{m\notin\mathcal B}W_{m\leftarrow n},
\end{equation*}
where $W_{m\leftarrow n}$ is the transition rate from $n$ to $m$. For a finite irreducible ladder and $J_{\rm out}>0$, stationary visits and excursions provide the exact relations	
\begin{equation}\label{eq:secIII_window_renewal}
		\langle t_{\rm dwell}\rangle=\frac{P_{\mathcal B}}{J_{\rm out}},
		\qquad
		\langle t_{\rm away}\rangle=\frac{1-P_{\mathcal B}}{J_{\rm out}}.
\end{equation}
The stationary weight of the interval is the fraction of time spent there. It can therefore be increased either by prolonging residence	or by shortening excursions. Neither time measures initial loading:	$T_{0\to\mathcal B}$ is the mean first-entry time from vacuum, and even the first arrival in $\mathcal B$ need not establish the stationary distribution. For a single target level, Appendix~\ref{app:one_level_limits} resolves the excursion duration into the contributions of each	possible departure channel. Two-photon steps also make trapping population at one level more subtle. Even when the upward pair rate vanishes at $M$, an injection from $M-1$ reaches $M+1$ directly and bypasses the selected level.	The stationary cut balance implies
\begin{equation}\label{eq:secIII_bypass}
		p^{\rm ss}_{M+1}\geq
		\frac{G_{M-1}}{D_{M+1}}p^{\rm ss}_{M-1}
		\quad (D_{M+1}>0).
\end{equation}
Thus, whenever $G_{M-1}p^{\rm ss}_{M-1}>0$, population above $M$ is unavoidable even if $G_M=0$. Ordinary loss can also take population out of $M$. Single-photon recovery restores population after losses, including transfers between the two parity subsequences of the pair	source, while selective removal returns population from above the target. The stationary weight is governed by both the rates of escape	and the duration of the resulting excursions. Appendix~\ref{app:one_level_limits} gives the exact single-level escape--return relation and fidelity bound.

\subsection{Characterization of the quantum state}\label{sec:III_state_metrics}

The mean occupation $\bar n$ measures the brightness of the field, whereas $F$ compares its number fluctuations with those of a coherent field. Number squeezing is distinct from quadrature squeezing. For the	number-diagonal states considered here, $\langle a\rangle=\langle a^2\rangle=0$. Consequently, the quadrature $X_\theta=(ae^{-i\theta}+a^\dagger e^{i\theta})/\sqrt{2}$ has variance $(\Delta X_\theta)^2=\bar n+1/2$ at every phase angle, above the vacuum variance $1/2$ for any populated state. Even perfect number squeezing in a Fock state is accompanied by large quadrature fluctuations. This distinction holds at arbitrary occupation, including the broad	high-occupation states discussed below.

When the aim is to stabilize a prescribed number state $|M\rangle$, fluctuation suppression must be distinguished from concentration at	the desired occupation. We use the fidelity (squared convention) $\mathcal F_M=\langle M|\rho|M\rangle=p_M$ and the purity	$\mathcal P=\operatorname{Tr}(\rho^2)=\sum_n p_n^2$ for a diagonal state. Fidelity measures the population of the target, while purity measures the degree of mixing independently of where the population is located. A pure Fock state at a different occupation has unit purity and zero target fidelity. Thus neither brightness nor number squeezing alone ensures preparation of the intended state.

The Wigner function provides a phase-space description of the field. For number-diagonal states it is rotationally symmetric: $W_\rho(\alpha)=(2/\pi)e^{-2|\alpha|^2}\sum_n(-1)^n p_n L_n(4|\alpha|^2)$, where $\alpha$ is the complex phase-space coordinate and $L_n$ is the Laguerre polynomial. The oscillations of different Fock-state Wigner functions can partially cancel when their populations are mixed. Consequently, the negative volume $\mathcal N_W(\rho)=\tfrac12[\int d^2\alpha\,|W_\rho(\alpha)|-1]$ depends on the full number distribution, rather than just its first two moments. This definition is half the indicator $\int d^2\alpha\,|W_\rho(\alpha)|-1$ used in	Refs.~\cite{Kenfack2004,Walschaers2021}; the logarithm of the integral also defines a resource measure~\cite{Albarelli2018}. Since the negative volume of an ideal Fock state grows with occupation, we compare targeted states using the corresponding ideal target as a reference:
\begin{equation}\label{eq:normalized_wigner}
	\mathcal W_M(\rho)=\frac{\mathcal N_W(\rho)}{\mathcal N_W(|M\rangle\langle M|)},\qquad M>0.
\end{equation}
This normalization compares the negative volume with that of the intended Fock state, rather than with a reference that changes as the field evolves. A positive $\mathcal W_M$ signals Wigner negativity; $\mathcal W_M=1$ indicates equal negative volumes, not necessarily equal states. The ratio can exceed unity, for example when the population accumulates at occupations far above the target. Number squeezing, target fidelity, purity and Wigner negativity therefore characterize distinct aspects of a stationary field.


\section{Bright nonclassical stationary states}\label{sec:bright_stationary_states}
	
Pair injection and ordinary photon loss can sustain a bright field with sub-Poissonian number fluctuations when the injection rate decreases sufficiently rapidly across the populated region. We use the occupation dependence of a Josephson pair transition to illustrate this mechanism,
\label{sec:IV_broad}
\begin{equation}\label{eq:secIV_broad_profile}
		\begin{aligned}
		G_n&=\Gamma_2|w_n(\phi_{P,a})|^2,\\
		w_n(\phi)&=\sqrt{\frac{2}{(n+1)(n+2)}}L_n^{(2)}(\phi^2).
		\end{aligned}
\end{equation}
where $L_n^{(2)}$ is a generalized Laguerre polynomial and $\phi_{P,a}$ is the storage-mode participation in the pumped Josephson element. Since $w_0(\phi)=1$, the coefficient $\Gamma_2=G_0$ is the injection	event rate out of vacuum. Section~\ref{sec:josephson_source} derives the Josephson matrix element; here we prescribe the irreversible injection rate directly.

With only pair injection and ordinary loss, the sign of $2G_n-\kappa n$ determines whether the drift favors increasing or decreasing occupation. Where gain decreases with occupation, it reinforces the restoring action of loss around a stable balance point $2G_n=\kappa n$. The stationary occupation is therefore selected by the rates rather than prescribed in advance. At fixed effective rates, neither spectral anharmonicity nor a drive resonant with a particular storage transition is required: the number-diagonal storage Hamiltonian drops out of Eq.~\eqref{eq:secIII_population}.

The position of this balance is adjustable. Increasing $\Gamma_2/\kappa$ shifts the stable branch toward higher occupations, while increasing loss at fixed injection shifts it downward. Increasing $\phi_{P,a}$ moves the first suppression of gain to lower occupations, whereas decreasing it extends the first gain lobe. Scaling injection and loss together leaves the stationary distribution unchanged and changes only the time scale. In a physical realization, the pump and auxiliary parameters determine the effective rates.

A field can be strongly number squeezed without being close to a Fock state. For $\phi_{P,a}\simeq0.234$ and $\Gamma_2=\kappa$, the mean occupation is about 88, and the restoring drift reduces the standard deviation to 4.5 photons, compared with 9.4 for an equally bright coherent field ($F\simeq0.23$, or 6.4 dB of number-noise suppression). Yet the population spans several levels and the purity is only $\mathcal P\simeq0.063$ (Appendix~\ref{app:bright_broad_data}). The number fluctuations are small relative to the mean, not because the field occupies a single level but because the gain and loss drive it back toward a narrow occupation region.

The scale of nearly 90 photons is set by the chosen rates. It is distinct from the upper targeting range of the separately retuned localized family discussed below. That range also ends near $M=90$ for the reference prescription, but can be extended by shaping the global gain and removal profiles (Sec.~\ref{sec:IV_global_profiles}).

To concentrate the field around a prescribed level $M$, we combine the pair source with selective recovery below $M$ and cold removal above it. The two-photon bypass identified in Sec.~\ref{sec:III_access} makes both return pathways relevant.
\phantomsection\label{sec:IV_selective}

In Eq.~\eqref{eq:secIV_broad_profile} we set $\phi_{P,a}=\phi_M$, where $\phi_M^2$ is the first positive root of $L_M^{(2)}$, so that $G_M=0$. A single recovery tone centered at $\nu_{M-1}$ drives $M-1\to M$, with $c_{M-1}=10$ and $\delta_\nu=0.4$ MHz in	Eq.~\eqref{eq:distributed_recovery}. On the decreasing-frequency portion of the storage ladder, a cold spectral edge between $\nu_{M-1}$ and $\nu_M$ admits removal from $M+1$ but excludes	cold removal from $M$ to $M-1$. The source supplies pairs, the recovery tone repairs losses, and the cold reservoir removes overshoot. We use $\Gamma_2/\gamma_0=0.2$ and $\kappa/\gamma_0=0.01$, with the full rate profiles specified in Appendix~\ref{app:e8_rate_profiles}. Retuning the source participation and reservoir frequencies at each $M$ yields the family in Table~\ref{tab:secIV_state_properties}.
	
The ability to concentrate population at one occupation changes as the target increases. At $M=10$, nearly $98\%$ of the population occupies the selected level, and the number-noise suppression exceeds 21 dB. At $M=80$, more neighboring levels contribute to the distribution, reducing fidelity and purity to about $0.51$ and $0.28$, respectively. The field nonetheless contains nearly $78$ photons and retains about $45\%$ of the negative Wigner volume of $|80\rangle$. The statistics remain sub-Poissonian throughout Table~\ref{tab:secIV_state_properties} ($F\leq0.14$). These are separately retuned reservoirs: the increasing occupation tests how the same targeting prescription performs at different scales, rather than how a fixed device responds to increasing drive.
\begin{table}[t]
\caption{Stationary states of the one-tone frequency-resolved effective model. $M$ is the selected occupation, $\bar n$ the mean photon number, $F$ the Fano factor, $\mathcal F_M$ the target fidelity, $\mathcal P$ the purity, and $\mathcal W_M$ the normalized Wigner negativity defined in Eq.~\eqref{eq:normalized_wigner}. The pair-source participation and cold-band edge are selected separately for each $M$.}
		\label{tab:secIV_state_properties}
		\begin{ruledtabular}
			\begin{tabular}{cccccc}
				$M$ & $\bar n$ & $F$ & $\mathcal F_M$ & $\mathcal P$ & $\mathcal W_M$\\
				\hline
	10 & 9.97 & 0.00703 & 0.977 & 0.955 & 0.968 \\
	20 & 19.84 & 0.0263 & 0.926 & 0.858 & 0.903 \\
	40 & 38.93 & 0.102 & 0.712 & 0.519 & 0.654 \\
	80 & 77.69 & 0.139 & 0.508 & 0.282 & 0.449 \\
			\end{tabular}
		\end{ruledtabular}
\end{table}

\subsection{Preparation from classical fields}\label{sec:IV_preparation}

\begin{figure*}[t]
		\centering
		\includegraphics[width=\textwidth]{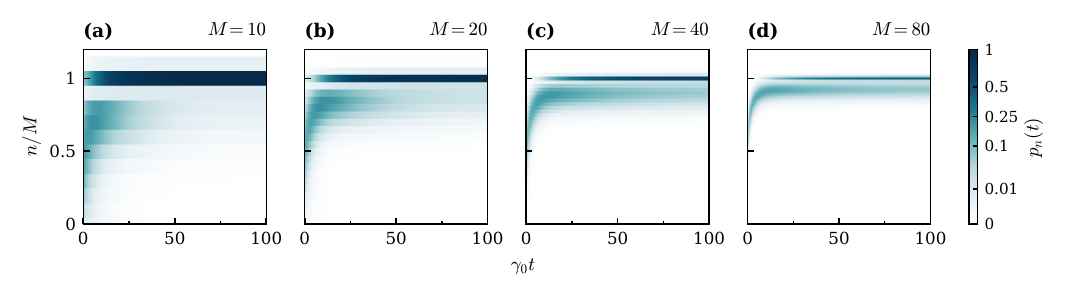}
		\caption{Population transport under one-tone recovery for (a) $M=10$, (b) $M=20$, (c) $M=40$, and (d) $M=80$. The initial states are phase-randomized coherent fields with mean photon number $M/2$. The occupation coordinate is $n/M$, and the rate profiles are selected separately for each target as in Appendix~\ref{app:e8_rate_profiles}. All panels share a probability scale from zero to one, with color coordinate $p_n(t)^{0.35}$ and colorbar labels giving the actual probabilities. Each occupation bin represents one Fock level; the displayed interval is $0\leq\gamma_0t\leq100$.}
		\label{fig:population_transport}
\end{figure*}

Preparation requires transporting population into the target region and subsequently confining it there. The phase-averaged coherent inputs in Fig.~\ref{fig:population_transport}, with $p_n(0)=e^{-M/2}(M/2)^n/n!$, have mean $M/2$, Poissonian statistics ($F=1$), and nonnegative Wigner functions. Pair injection initially shifts the distribution upward. As it approaches the target, selective recovery and removal increasingly govern the redistribution of population among nearby levels. This redistribution nearly empties the lower levels at $M=10$, while a lower-occupation tail persists for the brighter fields at $M=40$ and $80$.

\begin{figure}[t]
\centering
\includegraphics[width=\columnwidth]{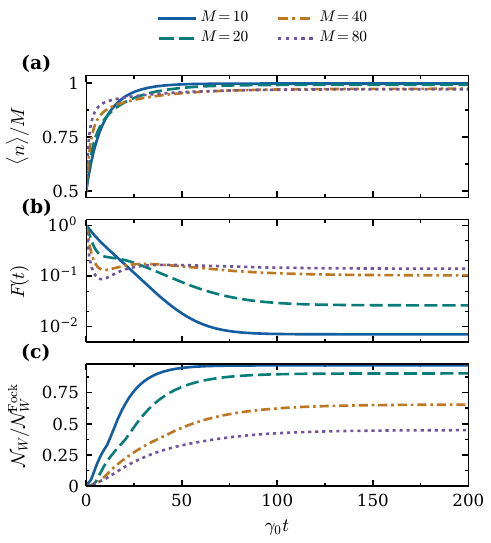}
\caption{Preparation dynamics for the states of Fig.~\ref{fig:population_transport}. (a) Mean occupation relative to the target $M$. (b) Fano factor $F(t)$ on a logarithmic scale. (c) Normalized Wigner negativity $\mathcal W_M(t)=\mathcal N_W(t)/\mathcal N_W^{\rm Fock}$, where the denominator refers to $|M\rangle$ [Eq.~\eqref{eq:normalized_wigner}]. The initial Poissonian distributions have mean occupation $M/2$, $F(0)=1$, and zero Wigner negativity. Line colors and styles identify the same targets throughout. Stationary values are given in Table~\ref{tab:secIV_state_properties}.}
		\label{fig:preparation_metrics}
	\end{figure}

Reaching a high mean occupation does not complete the formation of a nonclassical field. The remaining redistribution among nearby levels can have little effect on brightness while substantially changing the cancellation between their Wigner functions. At $M=80$, the mean completes $90\%$ of its initial-to-stationary change at $\gamma_0t=15$, but the normalized Wigner negativity reaches $90\%$ of its stationary value only at $\gamma_0 t=83$ [Fig.~\ref{fig:preparation_metrics}]. During preparation, the relative number variance can even become smaller than its stationary value while the Wigner negativity is still weaker. The negative volume depends on the individual Fock populations, not only on their variance; its stationary value relative to the target is about $0.97$ at $M=10$ and $0.45$ at $M=80$.

	\subsection{Control of stationary brightness and localization}
	\label{sec:IV_ablation}
	
	Recovery and cold removal determine where the bright field accumulates. Their roles can be separated by removing one channel at a time while leaving the pair source and all other rates unchanged (Table~\ref{tab:secIV_ablation}).

	\begin{table}[t]
		\caption{Stationary state after removing one engineered channel at a
			time. Pair injection and ordinary loss are fixed within each $M$ group;
			``no recovery'' sets $R_n=0$ and ``no cold'' sets
			$D_n^{\rm cold}=0$. The reported mean occupation, Fano factor and
			most probable level $n_{\rm peak}$ describe the resulting distributions.}
		\label{tab:secIV_ablation}
		\begin{ruledtabular}
			\begin{tabular}{ccccc}
				$M$ & Channels & $\bar n$ & $F$ & $n_{\rm peak}$ \\
				\hline
	20 & Reference & 19.84 & 0.0263 & 20 \\
	20 & No recovery & 17.50 & 0.113 & 18 \\
	20 & No cold & 46.23 & 0.176 & 47 \\
	40 & Reference & 38.93 & 0.102 & 40 \\
	40 & No recovery & 35.92 & 0.0873 & 36 \\
	40 & No cold & 94.87 & 0.120 & 95 \\
			\end{tabular}
		\end{ruledtabular}
	\end{table}
	
	Without recovery, losses displace the stationary peak below the target; without cold removal, renewed gain above the target can sustain a much brighter field. In either case the occupation-dependent source can still suppress number fluctuations. At $M=40$, removing recovery even reduces $F$ from about 0.10 to 0.087 while shifting the most probable occupation to 36. A small Fano factor is thus not evidence that the intended level has been stabilized.

	For the reference $M=40$ state, excursions initiated by ordinary photon loss account for about $96\%$ of the time spent away from the target (Appendix~\ref{app:bright_broad_data}); direct pair escape from $M$ is negligible. Improving localization therefore calls for shortening these excursions, rather than further suppressing injection out of $M$.

	\subsection{Distributed recovery and the return bottleneck}
	\label{sec:IV_distributed_recovery}

	A single recovery tone rapidly restores population from $M-1$.
	During an excursion, further losses can carry population to levels
	whose transition frequencies lie outside the principal recovery
	linewidth. The pair source must then supply much of the upward
	transport, even where its matrix element is suppressed near the target.
	Strengthening only the final recovery transition may leave these
	slower return steps largely unchanged.

	Cascaded photon addition can restore population after several photon
	losses \cite{Li2024,Liu2026AJCCascade}. Here we distribute a fixed
	summed effective recovery coefficient among selected transitions.
	The same four-transition prescription can be defined for any target
	$M\geq4$, addressing transitions $\mathcal J=\{M-4,M-3,M-2,M-1\}$ with the principal tone at $\nu_{M-1}$. We illustrate its effect at $M=40$, where about $71\%$
	of the reference population occupies the target, compared with about
	$98\%$ at $M=10$ (Table~\ref{tab:secIV_state_properties}). The size
	of the improvement depends on the return pathways at each target.

\begin{figure*}[t]
		\centering
		\includegraphics[width=\textwidth]{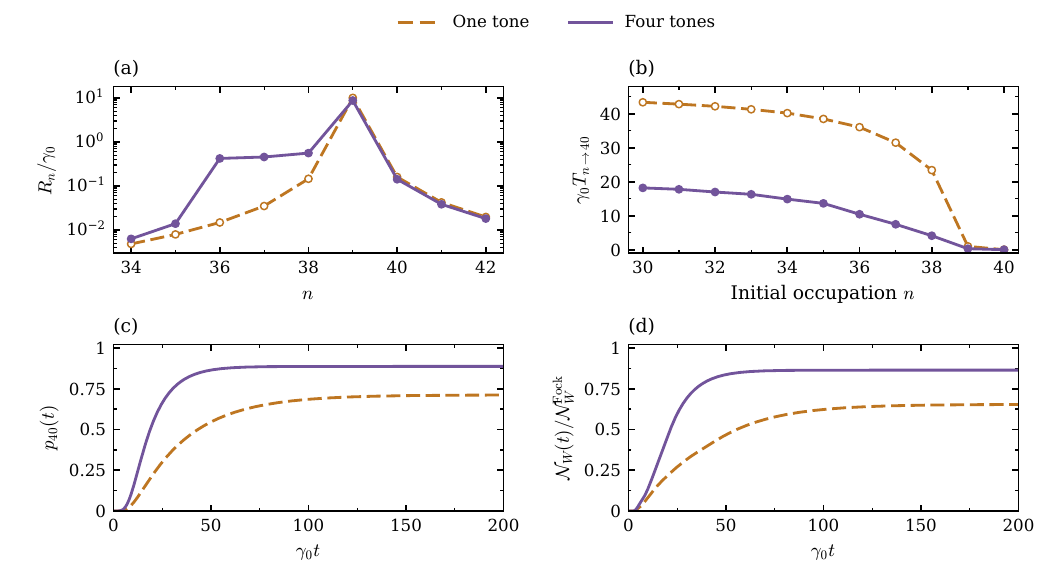}
		\caption{Distributed recovery at $M=40$. (a) Recovery rates for individual transitions $n\to n+1$, comparing one and four tones. (b) Mean first-passage time $T_{n\to40}$ from individual number states to the target. (c) Fidelity $p_{40}(t)$ and (d) normalized Wigner negativity $\mathcal W_{40}(t)=\mathcal N_W(t)/\mathcal N_W^{\rm Fock}$ with Fock reference $|40\rangle$, starting from identical phase-randomized coherent states of mean occupation 20. The summed Lorentzian recovery coefficient is 10 and the half-width is $0.4$ MHz for both reservoirs; all other rate profiles are unchanged.}
		\label{fig:distributed_recovery}
	\end{figure*}

	We retain about $87\%$ of the recovery coefficient in the principal
	tone, $c_{39}=10/1.15$, and divide the remainder equally among the
	preceding three transitions, $c_{36}=c_{37}=c_{38}=0.5/1.15$.
	The single-tone reference has $c_{39}=10$. Both profiles have
	$\sum_{j\in\mathcal J}c_j=10$ and $\delta_\nu=0.4$ MHz, with all
	other rates unchanged. This matches the sum of the Lorentzian
	coefficients, rather than the physical drive power or the sum of
	occupation-weighted transition rates. The additional tones strengthen
	the $n=36,37,38$ recovery steps with only a small reduction at $n=39$
	[Fig.~\ref{fig:distributed_recovery}(a)].

	The bottleneck lies below the principal recovery transition. The mean first-passage time $T_{n\to M}$ obeys the backward equation $\sum_{m\ne n}W_{m\leftarrow n}(T_{m\to M}-T_{n\to M})=-1$ for $n\ne M$, with $T_{M\to M}=0$. For one tone, approaching the last return step can take much longer than crossing it [Fig.~\ref{fig:distributed_recovery}(b)]. Four-tone recovery reduces the mean first-passage time from $n=38$ to the target from about $23\gamma_0^{-1}$ to $4\gamma_0^{-1}$. The same distinction appears during loading from a phase-averaged coherent field of mean 20: both reservoirs reach $n\geq36$ in about $11\gamma_0^{-1}$ on average, whereas the mean first-arrival time at $M=40$ drops from about $46\gamma_0^{-1}$ to $21\gamma_0^{-1}$. The additional tones accelerate the approach to the target rather than the initial rise in brightness.

	Shorter excursions also explain the increase in stationary fidelity. The residence time changes by only about $3\%$, whereas the mean excursion time falls from 0.72 to 0.24 in units of $\gamma_0^{-1}$ [Eq.~\eqref{eq:app_escape_return}]. In particular, after a loss to $M-1$, the mean return time decreases from 0.97 to 0.29. The balance of residence and return therefore raises the target population from 0.71 to 0.89.

	Keeping population closer to the target accelerates the emergence of nonclassicality and improves its stationary value. With identical initial fields, the four-tone reservoir reaches fidelity 0.70 about four times sooner and normalized Wigner negativity 0.60 about three times sooner [Fig.~\ref{fig:distributed_recovery}(c,d)]. The two thresholds are common to both reservoirs. In the stationary state, $\mathcal W_{40}$ increases from 0.65 to 0.86 and purity from 0.52 to 0.79, while $F$ falls from 0.10 to 0.021, corresponding to nearly 7 dB of additional number-noise suppression. The gains in these distinct properties originate in the same change in the return pathways.

	At fixed $\sum_jc_j$, further tones are useful when they strengthen
	slow return steps that carry appreciable population. Reallocating
	strength away from a heavily used return transition can instead
	lengthen excursions, and addressing transitions above the target
	can compete with cold removal. The resulting fidelity depends on
	the balance of escape and return rates, rather than the number of
	tones alone. The same return steps can also be addressed by broadening
	a single tone, at the expense of spectral selectivity.

	\subsection{Gain strength and spectral selectivity of recovery}
	\label{sec:IV_landscapes}
	Broadening a single recovery tone extends its response to transitions
	both below and above the target. To compare this control with gain,
	we fix $M=40$ and retain a single tone resonant with $39\to40$,
	with coefficient $c_{39}=10$. Varying $\delta_\nu$ changes the
	spectral coverage of recovery, while varying $\Gamma_2$ changes
	the supply of pairs at fixed source zero. Natural loss and cold
	removal are held fixed.

	\begin{figure*}[t]
		\centering
		\includegraphics[width=\textwidth]{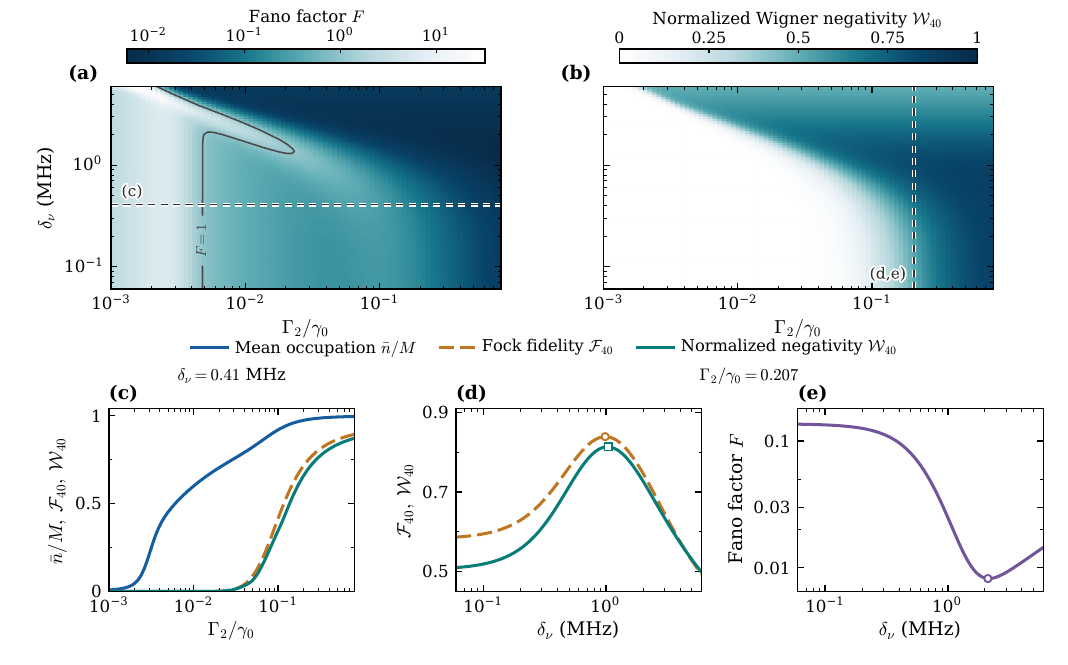}
		\caption{Stationary states under pair injection and single-tone recovery at $M=40$. (a) Fano factor $F$ and (b) normalized Wigner negativity $\mathcal W_{40}$ as functions of pair-injection strength $\Gamma_2/\gamma_0$ and recovery half-width $\delta_\nu$. The solid contour in (a) marks the coherent-state number-noise reference $F=1$. The dashed lines identify the sections in (c) and (d,e). (c) Normalized mean occupation $\bar n/M$, target fidelity $\mathcal F_{40}$ and normalized Wigner negativity at $\delta_\nu\simeq0.41$ MHz. (d) Fidelity and normalized Wigner negativity and (e) Fano factor at $\Gamma_2/\gamma_0\simeq0.207$. Open markers identify the sampled maxima in (d) and minimum in (e). The recovery coefficient is $c_{39}=10$ throughout; the source profile, ordinary loss and cold removal are those of the $M=40$ reference in Appendix~\ref{app:e8_rate_profiles}.}
		\label{fig:secIV_maps}
	\end{figure*}

	Establishing brightness requires less selective transport than forming a localized Wigner-negative field. This is apparent in the gain--bandwidth plane [Fig.~\ref{fig:secIV_maps}(a,b)], where sub-Poissonian statistics extend over a wider range of parameters than substantial Wigner negativity. The distinction arises because gain sets the supply of population, whereas the recovery spectrum influences its distribution near the target.

	At a half-width near 0.4 MHz, even weak gain ($\Gamma_2/\gamma_0\simeq0.01$) sustains 24 photons with $F\simeq0.43$, before appreciable localization or Wigner negativity develops. As gain increases, the field approaches the source zero near $M=40$, and further pair injection primarily replenishes lower occupations. Between $\Gamma_2/\gamma_0\simeq0.2$ and 0.8 the mean changes by less than one photon, yet fidelity rises from 0.73 to 0.89 and normalized negativity from 0.67 to 0.87 [Fig.~\ref{fig:secIV_maps}(c)].

	Broadening recovery affects the distribution differently. Initially it strengthens detuned return steps below the target, just as the added tones do in Fig.~\ref{fig:distributed_recovery}. At $\Gamma_2/\gamma_0\simeq0.21$, raising the half-width from 0.06 to about 1 MHz increases fidelity from 0.59 to 0.84 and normalized negativity from 0.51 to 0.81. Once recovery also addresses transitions above the target, it competes with cold removal and spreads population among nearby levels. At a half-width of about 5 MHz, both fidelity and normalized negativity have fallen to about 0.54 although the field remains centered close to 40 photons [Fig.~\ref{fig:secIV_maps}(d,e)].

	A mixture of neighboring number states can have very small relative variance while the Wigner oscillations of its components partially cancel. This is why the strongest number squeezing occurs near a broader recovery half-width (2.1 MHz, $F\simeq0.008$) than the largest sampled fidelity and negativity (near 1 MHz). At the minimum of $F$, the mean remains close to 40, but fidelity and normalized negativity are about 0.73 and 0.71. The recovery spectrum can favor either number squeezing or the preservation of target-state character.

	At the reference gain $\Gamma_2/\gamma_0=0.2$ and half-width
	$0.4$ MHz, the four-tone reservoir reaches fidelity $0.89$ and
	normalized negativity $0.86$ without broadening its resonances.
	A single tone can achieve comparable stationary quality at stronger
	gain [Fig.~\ref{fig:secIV_maps}(c)]. Increasing the half-width at
	fixed peak coefficient increases the integrated Lorentzian response;
	distributed recovery instead reallocates the response at fixed
	linewidth and summed coefficient. These controls modify different
	parts of the transport and need not have the same physical cost.

	\subsection{Storage-bath heating and excess loss}
	\label{sec:IV_thermal_robustness}

\begin{figure}[t]
		\centering
		\includegraphics[width=\columnwidth]{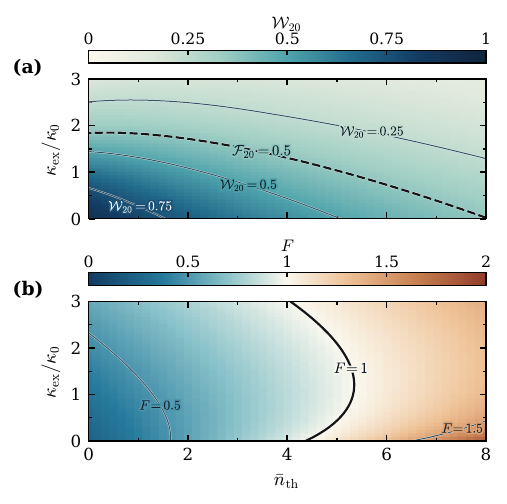}
		\caption{Stationary-state robustness against thermal excitation of the
			storage bath (occupation $\bar n_{\rm th}$) and additional cold
			single-photon loss ($\kappa_{\rm ex}$), relative to the natural
			loss rate $\kappa_0$ of each reference state.
			(a) Normalized Wigner negativity $\mathcal W_{20}$ of the localized
			$M=20$ single-tone state. The dashed contour marks target fidelity
			$\mathcal F_{20}=1/2$; the thin contours indicate selected negativity
			values. (b) Fano factor $F$ of the broad state generated by shaped
			pair injection and ordinary photon loss. The thick curve marks the
			boundary $F=1$ between sub- and super-Poissonian statistics.
	The engineered rates are held fixed for each state family.}
		\label{fig:secIV_robustness}
	\end{figure}

	The preceding results rely on a balance between the engineered
	transport and ordinary photon loss. Heating of the storage bath
	introduces additional transitions in both directions, whereas an
	additional cold loss channel increases only the downward rate. To
	separate their effects, we take $\kappa_0$ to be the natural zero-temperature
	storage loss rate (the coefficient $\kappa$ of the unperturbed reference state) and $\bar n_{\rm th}$ to be the
	thermal Bose occupation of that bath. The environmental upward and
	downward rates are then $R_n^{\rm env}=\kappa_0\bar n_{\rm th}(n+1)$
	and $D_n^{\rm env}=[\kappa_0(1+\bar n_{\rm th})+\kappa_{\rm ex}]n$,
	respectively. We vary $\bar n_{\rm th}$ and the additional loss ratio
	$\kappa_{\rm ex}/\kappa_0$ while keeping the source and any selective
	reservoirs fixed. The two state families in Fig.~\ref{fig:secIV_robustness}
	are the localized single-tone reference at $M=20$ (Table~\ref{tab:secIV_state_properties})
	and the broad pair-injected state near 90 photons.

	Thermal excitation and additional cold loss redistribute population away from the target, but neither necessarily destroys nonclassicality. In Fig.~\ref{fig:secIV_robustness}(a), Wigner negativity survives well beyond the contour on which the target contains half the stationary population. With no excess loss, raising $\bar n_{\rm th}$ from zero to eight reduces fidelity from about 0.93 to 0.50 and $\mathcal W_{20}$ from 0.90 to 0.37. Even when extra loss at $\kappa_{\rm ex}=3\kappa_0$ leaves only about a quarter of the population at the target, the cold-bath state retains $\mathcal W_{20}\simeq0.18$. All states in the displayed region remain number squeezed and Wigner-negative ($\mathcal W_{20}\gtrsim0.14$).

	Heating and loss also need not degrade localization in the same way. When extra loss strongly biases the transport downward, thermal upward transitions can partially compensate it. At $\kappa_{\rm ex}=3\kappa_0$, weak heating initially raises $\mathcal W_{20}$ from about 0.18 to 0.20 before further heating reduces it.

	For the broad pair-injected state, the competition between heating
	and excess loss can be understood from the exact drift and fluctuation
	balance [Eqs.~\eqref{eq:secIII_drift_noise} and \eqref{eq:secIII_covariance}].
	The environmental contributions to the first and second jump moments are
	\begin{equation}\label{eq:environment_jump_moments}
	\begin{aligned}
	 A_{\rm env}(n)&=\kappa_0\bar n_{\rm th}-(\kappa_0+\kappa_{\rm ex})n,\\
	 B_{\rm env}(n)&=\kappa_0[(2\bar n_{\rm th}+1)n+\bar n_{\rm th}]
	 +\kappa_{\rm ex}n.
	\end{aligned}
	\end{equation}
	Heating shifts the drift by an occupation-independent term, but increases the second jump moment by an amount that grows linearly with occupation. It can therefore destroy number squeezing without substantially changing the balance that sustains brightness. In the absence of excess loss, raising $\bar n_{\rm th}$ from zero to eight changes the mean only from about 88 to 91 photons while $F$ rises from 0.23 to 1.96.

	Additional cold loss reduces the effective thermal occupation of the combined environmental channels to $\kappa_0\bar n_{\rm th}/(\kappa_0+\kappa_{\rm ex})$, with total damping $\kappa_0+\kappa_{\rm ex}$. The accompanying increase in damping shifts the source--loss balance and adds downward jump fluctuations. At moderate excess loss the cooling effect can dominate, extending the thermal range of number squeezing, but further loss reverses this benefit [Fig.~\ref{fig:secIV_robustness}(b)]. The $F=1$ crossing moves from $\bar n_{\rm th}\simeq4.4$ to about 5.3 near $\kappa_{\rm ex}/\kappa_0=1.2$, then back to about 4.1 at a ratio of three (interpolated from the sampled grid). At $\bar n_{\rm th}=4$, the moderate excess loss reduces $F$ from 0.93 to 0.84 at the expense of brightness, lowering the mean from about 89 to 76 photons. For a localized field, extra loss can additionally weaken confinement.

	\subsection{Global gain profiles and high-occupation states}
	\label{sec:IV_global_profiles}

	The occupation dependence of the gain determines both the supply
	of population near the target and its transport to other parts of
	the ladder. As an example independent of the Josephson matrix
	element, we keep recovery and cold removal fixed and use the pair
	injection profile
	\begin{equation}
		\label{eq:secIV_polynomial_gain}
		\frac{G_n}{\gamma_0}=g_{\rm alt}(n+1)\,[\max(1-n/M,0)]^2.
	\end{equation}
	where $g_{\rm alt}$ is a dimensionless gain coefficient. Injection
	vanishes at and above $M$. At $M=40$ and $g_{\rm alt}=0.8$, this
	profile increases fidelity from 0.71 to 0.85 and lowers $F$ from
	0.10 to 0.031. The mean first-entry time from vacuum into $n\geq M$
	decreases from about $54\gamma_0^{-1}$ to $21\gamma_0^{-1}$.
	The source normalizations differ, so this comparison illustrates
	another way to sustain and localize the field rather than an
	advantage at matched injection strength.

	Nonlinear gain and loss can suppress intensity fluctuations
	\cite{Nguyen2023NonlinearGain,Rivera2023NonlinearBIC,Pontula2025NonlinearLoss},
	and strongly nonlinear dissipation can also produce bistable responses
	\cite{Pontula2025NonlinearLoss}.
	For the pair-injected field, the gain far above the target becomes
	particularly important as $M$ increases. In the reference family,
	retuning the source root and selective reservoir frequencies at each
	$M$ maintains target-centered states through $M=90$
	(Fig.~\ref{fig:secIV_reference_scaling}). This is distinct from the
	pair-only state near 90 photons, for which no target was prescribed.
	Above the source zero, pair injection can recover strength. A pair
	transition can bypass the target, and beyond the finite cold-removal
	band ordinary loss can balance the renewed gain at much larger
	occupations. The drift $A(n)=2G_n+R_n-D_n$ can then support another
	stable region. The stationary weights of the two regions depend on
	the currents connecting them throughout the ladder.

	When the target region and a remote occupation band are simultaneously populated, their separation can produce large number fluctuations even if the population within each band is narrowly distributed. For the reference reservoir parameters, this redistribution occurs near $M=91$, where the Fano factor reaches approximately 35 (Table~\ref{tab:high_occupation}). Number squeezing reappears as the remote band becomes dominant, yielding mean occupations of about 421 and 556 photons for $M=92$ and $120$, respectively, with number-noise suppression of approximately 10 dB. The onset of population redistribution and the magnitude of the fluctuations depend on the relative strengths and occupation dependence of the gain, recovery, and removal processes. Shaping these processes therefore provides control over both the accessible occupation range and the quantum statistics of the stationary field.

	\begin{table}[t]
		\caption{High-occupation stationary states of the effective rate model.
			The reference prescription is specified in
			Appendix~\ref{app:e8_rate_profiles}. The modified prescriptions double
			the cold-removal amplitude at fixed spectral support or multiply the
			pair rate by the envelope in Eq.~\eqref{eq:high_gain_tail}.
			The rates are retuned separately at each target $M$.
			Entries denoted by $\simeq0$ have $\mathcal F_M<10^{-6}$.}
		\label{tab:high_occupation}
		\begin{ruledtabular}
			\begin{tabular}{lrrrr}
				Profile & $M$ & $\bar n$ & $F$ & $\mathcal F_M$\\
				\hline
				Reference & 90 & 88.7 & 0.162 & 0.581\\
				Reference & 91 & 370.5 & 34.6 & 0.082\\
				Reference & 92 & 420.9 & 0.106 & $\simeq0$\\
				$2\times$ cold removal & 92 & 90.8 & 0.098 & 0.645\\
				Tail-limited gain & 100 & 99.9 & 0.028 & 0.589\\
				Tail-limited gain & 110 & 110.5 & 0.008 & 0.465\\
				Tail-limited gain & 120 & 156.5 & 0.052 & $\simeq0$\\
			\end{tabular}
		\end{ruledtabular}
	\end{table}

	The occupation of the remote band is itself controlled by the global rate profiles. Strengthening cold removal increases the downward current within its spectral band: doubling its amplitude restores localization at $M=92$, but at $M=100$ population again accumulates in the remote band because the spectral support has not changed. Alternatively, gain can be suppressed above the target without modifying injection below it. We use the effective envelope

	\begin{equation}
		\label{eq:high_gain_tail}
		G_n^{\rm tail}=G_n\exp\!\left[-\left(\frac{\max(n-M,0)}{0.25M}\right)^4\right].
	\end{equation}
	which restores target-centered states at $M=100$ and 110. At
	$M=110$, $F\simeq0.008$ corresponds to about 21 dB of number-noise
	suppression. Over $99.9\%$ of the stationary probability lies
	within $|n-M|\leq\sqrt M$, even though less than half occupies the
	individual target state. With the same envelope at $M=120$, the
	field forms near 157 photons and remains number squeezed.
	Requiring the mean occupation to lie within $10\%$ of $M$ and at
	least half of the population within $|n-M|\leq\sqrt M$
	(Appendix~\ref{app:scaling_figures}), the reference, doubled-removal
	and tail-suppressed families remain centered on their targets through
	$M=90$, 92 and 112, respectively
	(Fig.~\ref{fig:secIV_profile_scaling}). The accessible occupation
	range is thus a property of the global dissipative profiles. The
	independently specified gain-tail envelope illustrates this control
	within the ideal effective-rate model.

	\section{Josephson source of occupation-dependent pair injection}
	\label{sec:josephson_source}
	
	The targeted states of Sec.~IV rely on control over two different properties of the number ladder: the occupation dependence of pair injection and the selectivity of the single-photon return transitions. Josephson nonlinearities provide a physical means of controlling both. A static element produces an anharmonic storage spectrum, whereas a driven element produces occupation-dependent conversion amplitudes. Coupling the latter to a dissipative auxiliary makes the conversion irreversible. The same nonlinearity that gives the pair source its occupation dependence also permits competing transitions.

	\subsection{Static spectrum and pumped pair transitions}
	
	Consider a storage mode $a$ coupled to a controller mode $b$ through a
	static Josephson element, so that the state of the controller affects
	the storage spectrum. A separate pumped Josephson element couples $a$
	to a lossy auxiliary $c$. The Hamiltonian is

	\begin{equation}\label{eq:V_hamiltonian}
		\begin{aligned}
			H(t)&=H_0+H_S+H_P(t),\\
			H_0&=\sum_{\mu=a,b,c}\hbar\omega_\mu\mu^\dagger\mu,\\
			H_S&=E_{S,0}\left(1-\cos\Phi_S-\tfrac12\Phi_S^2\right),\\
			H_P(t)&=\delta E_P\cos(\Omega_Pt)(1-\cos\Phi_P),\\
			\Phi_S&=\phi_{S,a}Q_a+\phi_{S,b}Q_b,\\
			\Phi_P&=\phi_{P,a}Q_a+\phi_{P,c}Q_c,
		\end{aligned}
	\end{equation}
	Here $Q_\mu=\mu+\mu^\dagger$, $E_{S,0}$ is the static Josephson energy,
	$\delta E_P$ the energy modulation amplitude, and $\Omega_P$ its angular
	frequency. The coefficients $\phi_{X,\mu}$ are the zero-point phase amplitudes of
	mode $\mu$ across element $X=S,P$. The quadratic part of
	the static cosine is already included in the linearized normal-mode
	frequencies and is therefore subtracted from $H_S$. The modulation acts
	on the full even cosine, including its quadratic and higher-order
	conversion terms. Circuit-mode quantization relates the frequencies and
	phase participations to the electromagnetic modes
	\cite{Nigg2012,Minev2021,Blais2021,Bourassa2012}.

	The location of a zero in the pair-conversion amplitude depends on the phase participation, not on the overall strength of the modulation. If the static and driven nonlinearities share a circuit coordinate, changing that participation also changes the storage spectrum. In Eq.~\eqref{eq:V_hamiltonian} the two elements have separate participation parameters, allowing the pair-amplitude zero to be moved at fixed static spectrum within the model. Independent control in a physical circuit requires an appropriate design of the dressed normal modes.

	With the controller in vacuum, the number-diagonal part of the static
	interaction determines the storage spectrum when off-resonant
	occupation-changing terms can be neglected:

	\begin{equation}\label{eq:V_diagonal_spectrum}
		\begin{aligned}
			\frac{E_n}{h}={}&\nu_a^{(0)}n+\frac{E_{S,0}}{h}\Big[1
			-e^{-(\phi_{S,a}^2+\phi_{S,b}^2)/2}L_n(\phi_{S,a}^2)\\
			&\hspace{18mm}-\tfrac12\phi_{S,a}^2(2n+1)
			-\tfrac12\phi_{S,b}^2\Big].
		\end{aligned}
	\end{equation}
	Here $L_n$ is an ordinary Laguerre polynomial and $\nu_a^{(0)}$ is the
	linearized cyclic frequency. The nonuniform level spacings of this
	diagonal approximation allow a finite-band recovery source or cold
	reservoir to distinguish neighboring one-photon transitions.
	Number-selective control based on engineered Kerr spectra provides
	related context \cite{Damas2026}.

	The even pumped cosine preserves the combined number parity of $a$ and $c$. It allows $|n,0\rangle_{a,c}\rightarrow|n+2,2\rangle_{a,c}$ but excludes the odd-parity vertex $a^{\dagger2}c^\dagger$. The matrix element of the pair conversion contains the envelope $w_n(\phi_{P,a})$ of Eq.~\eqref{eq:secIV_broad_profile}, with its prefactor given in Appendix~\ref{app:josephson_filter}. Choosing $\phi_{P,a}^2$ at a root of $L_M^{(2)}$ closes the transition $M\to M+2$ without necessarily suppressing injection from neighboring levels. In particular, the bypass $M-1\to M+1$ remains available if its matrix element is nonzero, as in Eq.~\eqref{eq:secIII_cut}. Other parity-allowed transitions can also depopulate $M$. The occupation selectivity of the pair source thus complements, rather than replaces, selective recovery and removal. Occupation-dependent Josephson matrix elements govern pair conversion and selective pumping in superconducting circuits \cite{Armour2015,Baskov2025,Souquet2016}. Higher-order nonlinearities also modify parametric amplification \cite{Boutin2017}, and coherent multiphoton conversion can be used to engineer interactions between circuit modes or between a qubit and a resonator \cite{Vrajitoarea2020,Ayyash2024}.

	\subsection{Irreversible pair injection through a lossy auxiliary}
	
	After a pair conversion, the auxiliary loses its two excitations to
	the environment. When it returns rapidly to vacuum and remains weakly
	excited, the intermediate state can be eliminated. Let $\lambda$ be
	the occupation-independent angular-frequency coupling containing the
	pump and phase-participation prefactors, and $\kappa_c$ the one-photon
	damping rate of $c$. The angular detuning is
	$\Delta_n=(E_{n+2}-E_n)/\hbar+2\omega_c-\Omega_P$. The effective
	pair-injection rate is then

	\begin{equation}\label{eq:V_filtered_pair}
		\frac{G_n}{\gamma_0}\simeq
		\frac{2|\lambda|^2}{\gamma_0\kappa_c}
		\frac{|w_n(\phi_{P,a})|^2}{1+(\Delta_n/\kappa_c)^2}.
	\end{equation}
	The occupation dependence of the rate has two origins: the squared conversion amplitude $|w_n|^2$ and the spectral response of the auxiliary. The intermediate state contains two auxiliary excitations and consequently has a population decay rate $2\kappa_c$, giving the Lorentzian an angular half-width $\kappa_c$. When the detunings are small compared with this width across the populated transitions, the response is approximately flat and Eq.~\eqref{eq:V_filtered_pair} reduces to the reference gain profile of Sec.~IV with $\Gamma_2=2|\lambda|^2/\kappa_c$. A narrower response can instead weaken loading steps far from the pump resonance, even when their conversion amplitudes are large. The source bandwidth therefore affects the transport over the entire populated ladder, not only the transition into the target. Appendix~\ref{app:josephson_filter} gives the elimination and frequency conventions.

	This rate description assumes weak, resolved conversion. At stronger coupling, drive-induced shifts and changes in the effective jump operators can modify the dynamics \cite{Reiter2012,Breuer2002}. The static transition spacings, pumped participation and return reservoirs are independent inputs to the stationary examples (Appendix~\ref{app:e8_rate_profiles}); in a circuit they must be chosen consistently in the dressed eigenbasis, where the pair-amplitude zero can shift from its bare-ladder value.

	\subsection{Competing driven channels and microscopic source selectivity}
	\label{sec:V_competing_channels}
	
	The parity constraint permits much more than pair injection. Let $p$ denote the signed change in storage occupation and $q\geq1$ the number of auxiliary excitations created from vacuum. Any channel with even $p+q$ is allowed by parity, including $(p,q)=(3,1)$ and $(-3,1)$ as well as the desired $(2,2)$ conversion. Because the modulation has two Fourier components, energy can be supplied to or extracted from the modes. Which processes are appreciable depends on their matrix elements and detunings. High-order Josephson wave mixing provides routes to multiphoton conversion and dissipation \cite{Mundhada2019,Vanselow2026}. Off-resonant processes and other nonlinear terms can accompany the desired dissipative interaction \cite{Vanselow2026}. In the weak-drive, linewidth-resolved regime the channel rates are

	\begin{equation}\label{eq:V_signed_source_rate}
		\begin{aligned}
			\frac{g_{n\to n+p}^{(p,q)}}{\gamma_0}
			&\simeq\frac{|V_{n,0}^{p,q}|^2qK}{f_\gamma}
			\sum_{\sigma=\pm1}
			\frac{1}{(qK/2)^2+(\delta^\sigma_{n,p,q})^2},\\
			\delta^\sigma_{n,p,q}
			&=\Delta_{n,p}+q\nu_c+\frac{\sigma\Omega_P}{2\pi}.
		\end{aligned}
	\end{equation}
	Here $V_{n,0}^{p,q}$ is the pump Fourier matrix element in cyclic-frequency
	units, $\Delta_{n,p}=(E_{n+p}-E_n)/h$ the signed storage energy difference
	in the same units, $\nu_c=\omega_c/(2\pi)$ the auxiliary frequency, and
	$K=\kappa_c/(2\pi)$ its one-photon population-decay rate expressed in
	cyclic-frequency units. The $q$-excitation intermediate state has
	linewidth $qK$ and Lorentzian half-width $qK/2$. We use
	$f_\gamma=\gamma_0/(2\pi)=1$ kHz in the microscopic source and stationary-resource
	calculations. The sum over $\sigma$ accounts for the two pump sidebands.
	Equation~\eqref{eq:V_signed_source_rate} gives the channel-resolved rate
	of first emission from the auxiliary; its use in the stationary transport
	model assumes rapid reset between conversions.

	To quantify loading into $M$ and escape from it, write
	$g_n^{(p,q)}\equiv g_{n\to n+p}^{(p,q)}$ and define

	\begin{equation}\label{eq:V_source_metrics}
		\begin{aligned}
		\mathcal S_n&=\frac{g_n^{(2,2)}}{\sum_{(p,q)\in\mathcal C_n}g_n^{(p,q)}},\\
		\Gamma_M^{\mathrm{para}}&=\sum_{\substack{(p,q)\in\mathcal C_M\\(p,q)\ne(2,2)}}g_M^{(p,q)}.
		\end{aligned}
	\end{equation}
	The set $\mathcal C_n$ includes the retained even-parity channels with $p\ne0$, $q\geq1$ and $n+p\geq0$. A large $\mathcal S_{M-2}$ means that pair injection dominates the pump-induced storage transitions out of $M-2$, but does not imply that loading is fast: all the conversion rates may be small. Conversely, even a selective source at $M-2$ can depopulate $M$ through different conversions. The escape rate $\Gamma_M^{\mathrm{para}}$ measures that contribution to the total departure rate, independently of the selectivity of loading.

\begin{figure}[t]
		\centering
		\includegraphics[width=\columnwidth]{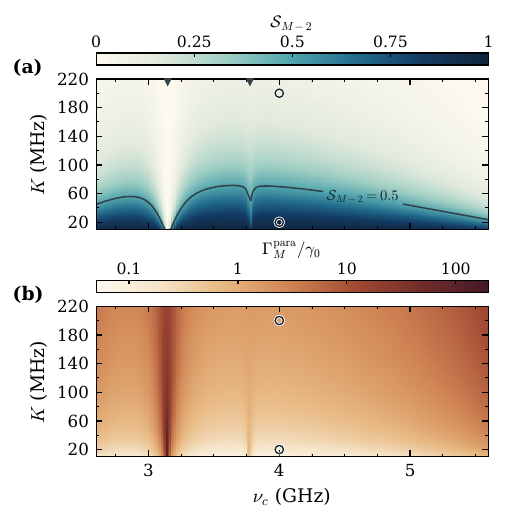}
		\caption{Microscopic loading and escape for $M=40$ as functions
		of auxiliary frequency $\nu_c$ and linewidth $K$ for the independently
		pumped branch.
		(a) Pair-channel fraction $\mathcal S_{M-2}$, with a contour at $0.5$
		where the desired and combined competing rates are equal. Triangles
		mark the $(-4,2)$ and $(-5,3)$ resonances at $n=M-2$.
		(b) Pump-induced escape rate $\Gamma_M^{\mathrm{para}}/\gamma_0$
		(logarithmic scale). Circles mark $\nu_c=4$ GHz and $K=20,200$ MHz,
		the reference settings in Sec.~\ref{sec:VII_competing_resources}.
		The pump is retuned to $M-2\to M$ at fixed $\delta E_P/h=109.703$ MHz;
		both sidebands and even-parity channels with $p=\pm1,\ldots,\pm8$,
		$q=1,\ldots,8$ are retained.}
		\label{fig:source-selectivity}
	\end{figure}

	Figure~\ref{fig:source-selectivity} uses the same target $M=40$ as the
	recovery comparisons in Figs.~\ref{fig:distributed_recovery}
	and~\ref{fig:secIV_maps}. At each auxiliary frequency the pump is tuned
	to load the target, $\Omega_P/(2\pi)=\Delta_{M-2,2}+2\nu_c$, with fixed
	modulation amplitude and phase participations ($\phi_{P,c}=0.30$).
	The selected root makes $g_M^{(2,2)}=0$, so all retained storage-changing
	pump-induced rates at $M$ contribute to $\Gamma_M^{\mathrm{para}}$.

	At certain auxiliary frequencies, a competing conversion becomes
	resonant and the desired loading fraction drops sharply. Substituting
	the pump resonance condition into Eq.~\eqref{eq:V_signed_source_rate}
	gives

	\begin{equation}\label{eq:V_competing_detuning}
	\delta^\sigma_{n,p,q}=\Delta_{n,p}+\sigma\Delta_{M-2,2}
	+(q+2\sigma)\nu_c.
	\end{equation}
	When $\delta^\sigma_{n,p,q}=0$, a competing transition can become as important as the desired pair channel even though the pump remains resonant with loading. The dips in Fig.~\ref{fig:source-selectivity}(a) near $3.15$ and $3.78$ GHz arise mainly from the $(-4,2)$ and $(-5,3)$ channels, respectively. Both occur on the $\sigma=+1$ sideband and remove storage photons while creating auxiliary excitations. Because of anharmonicity, their resonance frequencies depend on the initial occupation; the same processes can therefore enhance escape from $M$ at slightly different frequencies [Fig.~\ref{fig:source-selectivity}(b)]. Resonance widths smaller than the map spacing of about 19 MHz may not have their peak heights resolved.

	Away from competing resonances, the auxiliary linewidth has opposite effects on loading and escape. At fixed pump amplitude, the resonant contribution to $g_{M-2}^{(2,2)}$ scales as $K^{-1}$, whereas a far-detuned rate grows linearly with $K$ as long as $qK/2\ll|\delta^\sigma_{n,p,q}|$. Thus broadening the response reduces the resonant replenishment of population and simultaneously strengthens off-resonant conversion pathways. These scalings require weak conversion and rapid auxiliary reset. At $\nu_c=4$ GHz, increasing $K$ from 20 to 200 MHz reduces the desired pair rate from about $2.1\gamma_0$ to $0.21\gamma_0$, while the escape rate grows from $0.16\gamma_0$ to $1.6\gamma_0$. The desired pair fraction falls from $92\%$ to $11\%$ over the same interval. The pair-amplitude zero at $M$ is unchanged; the degradation originates from the spectral response to the other transitions and the reduction of useful loading.

	The different effects of bandwidth on pair injection and recovery illustrate the importance of the pathways a reservoir addresses. Broadening recovery can accelerate return to the target (Fig.~\ref{fig:secIV_maps}), while broadening the pair-source response can weaken loading and enhance escape. The resulting competition with recovery, cold removal and ordinary loss determines the stationary photon statistics and hence the survival of their quantum resources (Sec.~\ref{sec:VII_competing_resources}).

	
	
	\section{Two-oscillator extension: collective-mode entanglement}\label{sec:two_oscillator_extension}
	\subsection{Physical normal modes and sufficient entanglement witness}
	\label{sec:two_mode}
	
	A single excitation of the symmetric mode of two coupled oscillators is
	in a coherent superposition of excitations in the two local modes.
	Suppressing fluctuations in the number of symmetric-mode photons can
	sustain entanglement between the local oscillators. Consider two identical
	resonators with local annihilation operators
	$a_1,a_2$ and coherent exchange rate $J$ \cite{Gao2019}:
	\begin{equation}\label{eq:VI_coupled_H}
		H_{12}=\hbar\omega\sum_{i=1}^{2}a_i^\dagger a_i+
		\hbar J(a_1^\dagger a_2+a_2^\dagger a_1).
	\end{equation}
	The symmetric and antisymmetric normal modes,
	$a_\pm=(a_1\pm a_2)/\sqrt2$, have frequencies $\omega\pm J$.
	We stabilize $a_+$ by occupation-selective pair injection, recovery
	and removal, and cool $a_-$ independently. In the independent-mode
	limit the stationary state is a product in the normal-mode basis,
	$\rho_{+,-}^{\rm ss}=\rho_+^{\rm ss}\otimes\rho_-$, where
	$\rho_+^{\rm ss}=\sum_n p_n^{\rm ss}|n\rangle_+\langle n|$ and
	$\rho_-=|0\rangle_-\langle0|$ for ideal cooling. Selective preparation
	of collective modes is an established reservoir-engineering strategy,
	from squeezed field modes and many-body eigenmodes to nonclassical
	oscillator normal modes \cite{Pielawa2007AtomicEPR,MoraesNeto2017ManyBody,
		MoraesNeto2014Networks,MoraesNeto2022OptomechNetworks}. Symmetric pumping can address $a_+$,
	while an antisymmetric coupling
	can cool $a_-$. Frequency-based selection of these modes requires
	resolving their splitting $2|J|$; couplings with the appropriate exchange
	symmetry can also distinguish them. Equal local linear-loss channels
	remain independent in the normal-mode basis. The product-state
	description assumes that the engineered reservoirs act separately on
	the two modes and that nonlinear mixing between them is negligible.

	A fixed number of symmetric-mode excitations with $a_-$ in vacuum
	corresponds to a coherent superposition of different local photon
	numbers whose sum is fixed. For a mixture of such states, the
	competition between interoscillator coherence and joint occupation
	provides an entanglement criterion. Let $N_+=a_+^\dagger a_+$,
	$\mu=\langle N_+\rangle=\bar n_+$, and
	$F=\mathrm{Var}(N_+)/\mu$. With the antisymmetric mode in vacuum,
	\begin{equation}\label{eq:VI_ent_witness}
		\begin{aligned}
			W&=|\langle a_1^\dagger a_2\rangle|^2
			-\langle a_1^\dagger a_1\,a_2^\dagger a_2\rangle\\
			&=\frac{\mu^2-\langle N_+(N_+-1)\rangle}{4}\\
			&=\frac{\mu(1-F)}4.
		\end{aligned}
	\end{equation}
	Separable states satisfy $W\leq0$ \cite{HilleryZubairy2006}.
	For $\mu>0$, collective number squeezing ($F<1$) therefore certifies
	entanglement between $a_1$ and $a_2$. Both the broad and localized
	states in Sec.~\ref{sec:bright_stationary_states} can generate
	entanglement under ideal cooling of the antisymmetric mode, including
	number-diagonal mixed states without quadrature squeezing or high
	Fock-state fidelity.

	Imperfect cooling of the antisymmetric mode modifies the correlations
	even if the symmetric-mode distribution is unchanged. For an
	independently prepared thermal state of $a_-$ with mean occupation
	$\bar n_{\mathrm{th},-}$, the witness becomes
	\begin{equation}\label{eq:VI_imperfect_cooling}
		W=\frac{\mu(1-F)-2\mu\bar n_{\mathrm{th},-}-\bar n_{\mathrm{th},-}^2}{4}.
	\end{equation}
	Each thermal contribution in Eq.~\eqref{eq:VI_imperfect_cooling}
	reduces $W$, even though $\mu$ and $F$ are unchanged. For a number-squeezed
	symmetric state, $W>0$ when
	$\bar n_{\mathrm{th},-}<\sqrt{\mu^2+\mu(1-F)}-\mu$.
	At fixed $F$ this bound approaches $(1-F)/2$ as $\mu$ increases.
	Even at $F=0$ the witness ceases to certify entanglement at
	$\bar n_{\mathrm{th},-}\geq1/2$. This is a boundary for the moment
	criterion; entanglement beyond it can be detected through the partial
	transpose of the full state.

	\subsection{Full-state entanglement and collective-mode controls}
	\label{sec:VI_logarithmic_negativity}

	To evaluate the correlations between the local oscillators we express
	the product of the independently prepared normal-mode states in the
	local basis using the balanced passive transformation $U_{\rm BS}$.
	This is a change of mode basis rather than an additional optical element. With one mode in vacuum, the same balanced passive transformation underlies the entanglement-potential measure of single-mode nonclassicality \cite{Asboth2005EntanglementPotential}. We quantify
	the resulting entanglement using logarithmic negativity
	\cite{VidalWerner2002,Horodecki2009},
	\begin{equation}\label{eq:VI_logneg}
		E_{\mathcal N}=\log_2\left\|\left[
		U_{\rm BS}(\rho_+^{\rm ss}\otimes\rho_-)U_{\rm BS}^\dagger
		\right]^{T_2}\right\|_1,
	\end{equation}
	where $T_2$ denotes partial transposition with respect to oscillator 2
	and $\|\cdot\|_1$ is the trace norm. A positive $E_{\mathcal N}$
	certifies entanglement and measures the departure of the partial
	transpose from positivity on a base-two logarithmic scale. Whereas
	$W$ tests a combination of low-order moments, $E_{\mathcal N}$
	depends on the full two-mode state. The Fano factor and target fidelity
	alone cannot determine its value.

	\begin{figure}[t]
		\centering
		\includegraphics[width=\columnwidth]{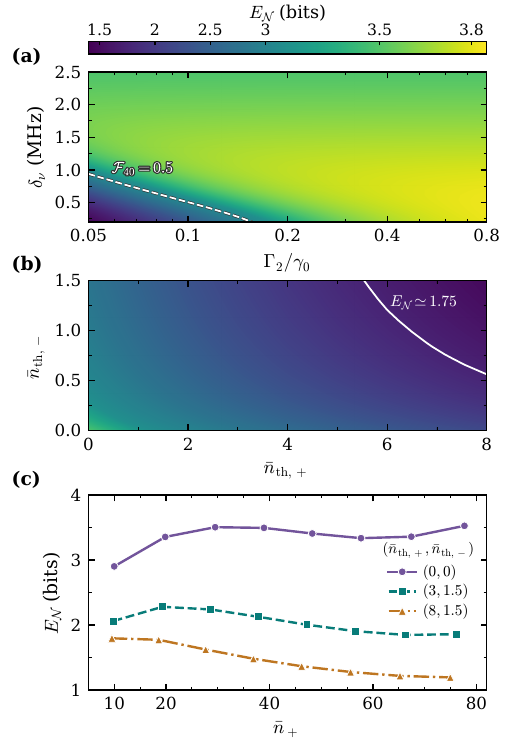}
		\caption{Logarithmic negativity between the physical oscillators
			for independently prepared symmetric and antisymmetric modes.
			(a) Dependence on the pair-injection strength and recovery half-width
			at $M=40$, with $a_-$ in vacuum and no thermal excitation of $a_+$.
			The dashed contour marks the target fidelity $\mathcal F_{40}=0.5$.
			(b) Dependence on the symmetric-mode bath occupation
			$\bar n_{\mathrm{th},+}$ and the independently prepared
			antisymmetric-mode thermal occupation $\bar n_{\mathrm{th},-}$
			at $M=40$, $\Gamma_2/\gamma_0=0.2$, and $\delta_\nu=0.4$ MHz.
			The solid contour marks $E_{\mathcal N}\simeq1.75$ bits, half
			the logarithmic negativity with both modes cold. The two maps share
			the same absolute color scale, with
			piecewise-linear normalization allocating equal color intervals
			to 1.4--3.2 and 3.2--3.85 bits.
			(c) $E_{\mathcal N}$ versus achieved mean occupation $\bar n_+$
			for targets $M=10,20,\ldots,80$ and the indicated independent
			thermal occupations, at the same gain and recovery half-width as
			in (b). Connecting lines guide the eye.}
		\label{fig:ideal_entanglement}
	\end{figure}

	The stationary field need not be close to the intended Fock state to
	generate substantial entanglement. In Fig.~\ref{fig:ideal_entanglement}(a),
	all the symmetric-mode states for the target $M=40$ are
	number squeezed, so Eq.~\eqref{eq:VI_ent_witness} guarantees entanglement
	when $a_-$ is in vacuum. At $\delta_\nu=0.2$ MHz, increasing $\Gamma_2/\gamma_0$ from 0.05 to about
	0.15 raises $E_{\mathcal N}$ from 1.44 to about 3 bits, although most
	of the population still lies outside the target.

	A smaller Fano factor does not necessarily imply stronger entanglement. Each Fock component of the symmetric mode produces a
	different superposition of local photon numbers, so the weights of
	these components matter, not just their variance. The greatest
	logarithmic negativity in Fig.~\ref{fig:ideal_entanglement}(a) is about
	3.82 bits, at $\Gamma_2/\gamma_0=0.8$ and $\delta_\nu\simeq0.49$ MHz.
	At the same injection strength, widening recovery to 1.35 MHz reduces
	$F$ from 0.011 to 0.0064, yet lowers $E_{\mathcal N}$ to 3.71 bits.
	As with Wigner negativity in Fig.~\ref{fig:secIV_maps}, the recovery
	conditions that best suppress number fluctuations need not maximize
	entanglement.

	\subsection{Independent thermal channels and entanglement retention}
	\label{sec:VI_thermal}

	Entanglement can deteriorate even without any change in the photon
	statistics of the stabilized mode. Thermal excitation of $a_-$ alters
	the correlations between the local oscillators, whereas heating $a_+$
	changes the stationary number distribution itself through the thermal
	transitions considered in Sec.~\ref{sec:bright_stationary_states}.
	The two thermal occupations $\bar n_{\mathrm{th},+}$ and
	$\bar n_{\mathrm{th},-}$ describe independent reservoirs rather than
	a common equilibrium temperature. Despite the different mechanisms,
	either can reduce entanglement by a comparable amount. For instance,
	the cold value of 3.49 bits falls to about 2.8 bits either when the
	symmetric mode is heated to $\bar n_{\mathrm{th},+}=3$ or when the
	antisymmetric mode is heated to $\bar n_{\mathrm{th},-}=1.5$. The
	fidelity of the stabilized mode falls from 0.71 to 0.44 in the first
	case but is unchanged in the second. With both sources of thermal
	excitation present, $E_{\mathcal N}\simeq2.13$ bits. Even at the largest
	thermal occupations in Fig.~\ref{fig:ideal_entanglement}(b), the
	oscillators retain about 1.48 bits of logarithmic negativity, although
	the moment criterion in Eq.~\eqref{eq:VI_imperfect_cooling} no longer
	detects entanglement.

	Increasing the number of stored photons can thus be counterproductive
	when the normal modes are imperfectly cooled. Figure~\ref{fig:ideal_entanglement}(c)
	shows this competition for a family of states whose source and selective
	reservoirs are retuned for each target at fixed $\Gamma_2/\gamma_0$
	and $\delta_\nu$. With both modes cold, entanglement initially grows
	(from 2.90 bits at $M=10$ to 3.50 bits at $M=30$) and then varies
	nonmonotonically around 3.3--3.5 bits up to $M=80$. Thermal excitation
	changes this behavior: at $(\bar n_{\mathrm{th},+},\bar n_{\mathrm{th},-})=(3,1.5)$,
	the largest sampled entanglement occurs at $M=20$ (2.28 bits), rather
	than at the brightest state (1.86 bits at $M=80$). For the hotter
	reservoirs $(8,1.5)$, the mean occupation grows from about 10 to 75
	photons while the logarithmic negativity falls from 1.80 to 1.19 bits.
	The added photons do not compensate for the changes in the symmetric-mode
	statistics and the admixture of thermal excitations from $a_-$.

	The cold-state plateau is not an intrinsic limit on entanglement at
	high occupation. Changing the recovery spectrum alters the weights
	of the Fock components that generate the local-number superpositions.
	At $M=80$, increasing $\delta_\nu$ from 0.3 to 0.6 MHz raises the
	logarithmic negativity from 3.08 to 3.88 bits with both modes cold
	(Appendix~\ref{app:entanglement_width}). Thus the photon statistics of
	the collective excitation and the cooling of the orthogonal mode
	provide separate means of controlling entanglement.

	\section{Quantum resources and operational consequences}
	\label{sec:resources}
	
	A small transmitted photon count can result either from loss in a sample or from a deficit of photons in the incident field. Number squeezing reduces this ambiguity and thereby makes the photon statistics established in Sec.~\ref{sec:bright_stationary_states} useful for sensing.

	\subsection{Single-mode quantum sensing}
	\label{sec:single_mode_sensing}
	
	Consider independently prepared, number-diagonal probes
	$\rho=\sum_n p_n|n\rangle\langle n|$ passing through a sample
	with unknown intensity transmissivity $\eta$ ($0<\eta<1$). Vacuum enters
	the unused loss port. Photon-number-resolving (PNR) detection of the
	transmitted field gives the probability $q_k(\eta)$ of counting $k$
	photons and the Fisher information $\mathcal I_{\rm PNR}$,
	\begin{equation}\label{eq:VII_thinning}
		\begin{aligned}
			q_k(\eta)&=\sum_{n\geq k}p_n{n\choose k}\eta^k(1-\eta)^{n-k},\\
			\mathcal I_{\rm PNR}(\eta)&=\sum_{k:q_k>0}
			\frac{[\partial_\eta q_k(\eta)]^2}{q_k(\eta)}.
		\end{aligned}
	\end{equation}
	The output remains diagonal in number, so photon counting attains
	its quantum Fisher information (QFI) for estimating $\eta$
	\cite{BraunsteinCaves1994,Paris2009}.
	For incident mean $\mu=\bar n$ and Fano factor $F$, the transmitted
	mean is $\eta\mu$ and the variance is $\eta^2\mu F+\eta(1-\eta)\mu$.
	The first term is the transmitted part of the incident number variance; the second is generated by the randomness of photon loss. Estimating $\eta$ from the mean of many independent counts gives the asymptotic information per preparation
	\begin{equation}\label{eq:VII_moment_bound}
		\mathcal I_{\rm PNR}\geq\mathcal I_{\rm mean}
		=\frac{\mu}{\eta(1-\eta+\eta F)}.
	\end{equation}
	For a coherent input of the same mean occupation, the transmitted
	count is Poissonian, with $\mathcal I_{\rm coh}=\mu/\eta$. The coherent-relative ratio is
	$R_{\rm coh}=\mathcal I_{\rm PNR}/\mathcal I_{\rm coh}$, so number squeezing ($F<1$)
	is sufficient for enhanced loss sensitivity relative to coherent-state
	counting for $0<\eta<1$.

	An incident Fock state $|n\rangle$ has binomial counting statistics
	and Fisher information $n/[\eta(1-\eta)]$ \cite{Adesso2009Loss}. If the incident number
	were also recorded for each preparation of a number-diagonal mixture,
	the joint input and output record would yield the average of these
	fixed-number information values. Observing only the transmitted
	count cannot increase that information. Thus the same mean occupation
	sets an upper bound on the accessible information, and
	\begin{equation}\label{eq:VII_information_fraction}
		\frac{1-\eta}{1-\eta+\eta F}\leq
		\frac{\eta(1-\eta)\mathcal I_{\rm PNR}}{\mu}\leq 1.
	\end{equation}
	The middle quantity is the fraction of the fixed-number information
	bound retained by photon counting. Its lower bound depends only on $F$
	and $\eta$, whereas its actual value depends on the full count distribution.

	Coherent-state counting is a shot-noise reference, but squeezing can also improve the sensitivity of Gaussian probes to loss. At the same incident mean photon number $\mu$, we optimize the Gaussian QFI over displacement and squeezing of a pure single-mode input
	\cite{Monras2007}, using the Gaussian QFI of Ref.~\cite{Pinel2013} and the pure-loss transformation \cite{Weedbrook2012} in Eq.~\eqref{eq:gaussian_loss_qfi}.
	The optimal division of energy between displacement and squeezing can vary with $\eta$. The Gaussian benchmark allows an optimal measurement without ancillary modes, whereas our stationary probes are measured by photon counting. The ratio $R_{\rm G}=\mathcal I_{\rm PNR}/\mathcal F_{Q,{\rm G}}^{\rm opt}$ exceeds unity when the prepared field is more sensitive to loss than any probe in this Gaussian family. The comparison is in information per independent preparation at equal incident energy, without accounting for preparation time or cost. The localized states with $M=10,20,40$ in Table~\ref{tab:secIV_state_properties} span nearly pure Fock states and brighter fields with appreciable population outside the target.

	\begin{table}[t]
		\caption{Information per independent preparation for estimating sample
			transmissivity $\eta=0.90$ using ideal photon-number-resolving detection.
			$R_{\rm coh}=\mathcal I_{\rm PNR}/(\mu/\eta)$ and
			$R_{\rm G}=\mathcal I_{\rm PNR}/\mathcal F_{Q,{\rm G}}^{\rm opt}$,
			where $\mathcal F_{Q,{\rm G}}^{\rm opt}$ is optimized over equal-energy pure
			single-mode Gaussian probes without ancillary modes. The inputs are the
			localized effective-model stationary states of Table
			\ref{tab:secIV_state_properties}.}
		\label{tab:VII_loss}
		\begin{ruledtabular}
			\begin{tabular}{ccccc}
				$M$ & $\mu$ & $\mathcal I_{\rm PNR}$ & $R_{\rm coh}$ & $R_{\rm G}$\\
				\hline
				10 & 9.97 & 104.8 & 9.45 & 1.60\\
				20 & 19.84 & 185.4 & 8.41 & 1.32\\
				40 & 38.93 & 255.3 & 5.90 & 0.85
			\end{tabular}
		\end{ruledtabular}
	\end{table}
	Increasing brightness supplies more photons with which to interrogate the sample, but the distribution can simultaneously become less favorable for sensing. At $\eta=0.90$, increasing $M$ from 10 to 40 raises the Fisher information from about 105 to 255, although the fraction of the fixed-number bound falls from 95\% to 59\% (Table~\ref{tab:VII_loss}). The two smaller targets surpass their optimized Gaussian references by about 60\% and 32\%, whereas the brightest state falls below its reference.

	\begin{figure}[t]
		\centering
		\includegraphics[width=\columnwidth]{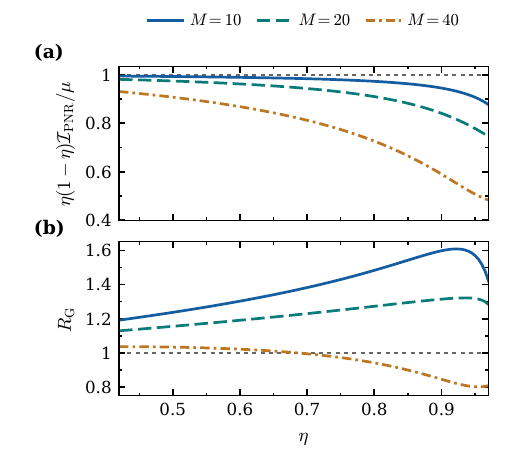}
		\caption{Estimation of sample transmissivity $\eta$ using the stationary
			number-diagonal states with targets $M=10,20,40$ of
			Table~\ref{tab:secIV_state_properties}. (a) Fraction of the fixed-number
			information bound $\mu/[\eta(1-\eta)]$ attained by photon counting,
			with $\mu$ the achieved incident mean occupation.
			(b) Ratio $R_{\rm G}$ to the QFI of pure single-mode Gaussian probes,
			optimized over displacement and squeezing at the same $\mu$ for
			each $\eta$. The dashed lines denote saturation of the information
			bound in (a) and equality with the optimized Gaussian reference
			in (b). Vacuum enters the loss port and detection is ideal.}
		\label{fig:loss-sensing-advantage}
	\end{figure}

	As the sample becomes more transparent, the fluctuations generated by loss become small relative to those already present in the incident field. Uncertainty in the incident photon number increasingly obscures the information carried by weak losses, so the benefit of localization is particularly pronounced at high transmissivity. In Fig.~\ref{fig:loss-sensing-advantage}(a), all three states retain more than 93\% of the fixed-number information bound at $\eta=0.42$; at $\eta=0.97$ the fractions are about 88\%, 75\%, and 48\% for $M=10,20,40$, respectively. The last value is more than twice the 23\% obtained by estimating transmission from the mean count alone. Thus the complete counting distribution carries information that the number variance alone does not capture, just as the individual Fock populations matter for entanglement in Sec.~\ref{sec:two_oscillator_extension}.

	The advantage over Gaussian probes depends on the response of both probe families to loss. The fraction of the fixed-number bound attained by the stationary states decreases with transmissivity, but the corresponding fraction for the optimized Gaussian probes has a different dependence on $\eta$. Consequently $R_{\rm G}$ for $M=10$ and $20$ first increases, reaching sampled maxima of 1.61 and 1.32 near $\eta=0.92$ and $0.94$, respectively, before declining [Fig.~\ref{fig:loss-sensing-advantage}(b)]. Both states outperform the Gaussian reference throughout the displayed interval. For $M=40$, the advantage is only about 4\% at the lower-transmissivity end and disappears near $\eta=0.69$.

	Receiver loss reduces the information about the sample by introducing additional uncertainty into the transmitted counts. For calibrated receiver transmission $\tau$, the two losses combine into a net transmission $T=\eta\tau$. Both the counting information and Gaussian QFI for $T$ acquire the factor $\tau^2$ when expressed for the sample parameter $\eta$. At $\eta=\tau=0.90$, the ratios to the correspondingly attenuated Gaussian reference are about 1.50, 1.28 and 0.94 for $M=10,20,40$, respectively; the advantage of the two smaller targets survives this additional loss.

	It is not necessary to resolve every possible count to retain the advantage. Finite resolution discards information when outcomes with different sensitivities to transmission are merged. At $\eta=0.90$ and unit receiver transmission, resolving counts through 8 and 17 for $M=10$ and $20$, respectively, while retaining all larger counts as one overflow event, suffices to exceed the optimized Gaussian QFI. Resolving through 9 and 19 retains at least 99\% of the ideal counting information. Appendix~\ref{app:loss_sensing} gives the resolution required across the transmissivity interval and the optimization with an unrestricted Gaussian measurement.

	A field with a small number variance need not have a squeezed quadrature to be sensitive to a displacement in phase space. Consider the encoding $U_s=\exp(-isX_\theta)$ of a real displacement parameter $s$, with $X_\theta$ the quadrature defined in Sec.~\ref{sec:III_state_metrics}. For a number-diagonal probe the QFI for $s$ is independent of the quadrature angle,
	\begin{equation}\label{eq:VII_disp_qfi}
		\mathcal F_Q(\rho,X_\theta)=2\sum_{n\geq0}(n+1)
		\frac{(p_n-p_{n+1})^2}{p_n+p_{n+1}},
	\end{equation}
	where vanishing-denominator terms are omitted. In this convention, a
	coherent state has QFI 2. We use the displacement metrological power
	$\mathcal M=\max\{0,\mathcal F_Q/4-1/2\}$, which is half the
	measure of Ref.~\cite{Kwon2019} in this quadrature convention.
	With this normalization, $\mathcal M$ is zero for coherent states
	and equals $n$ for $|n\rangle$.
	Unlike loss estimation relative to the Gaussian reference, displacement metrological power increases with target occupation in these three examples, taking values of about 9.6, 17.9 and 26.7 for the states in Table~\ref{tab:VII_loss}. These states can therefore improve displacement estimation despite their lack of quadrature squeezing (Sec.~\ref{sec:III_state_metrics}). The two sensing tasks respond differently to the same photon-number statistics (Appendix~\ref{app:loss_sensing}).

	\subsection{Quantum-resource survival with competing pump channels}
	\label{sec:VII_competing_resources}

	The usefulness of a stationary field for loss estimation depends on how effectively its reservoirs counteract departures from the desired occupation. In a Josephson source, the same drive that replenishes the field can also displace population from the target through competing conversions (Sec.~\ref{sec:V_competing_channels}). To examine their combined effect on the stationary statistics at $M=40$, we fix $\nu_c=4$ GHz, away from the pronounced competing resonances of Fig.~\ref{fig:source-selectivity}, and tune the pump to the pair transition from $M-2$ to $M$. We vary $P=\delta E_P/h$ and $K=\kappa_c/(2\pi)$, keeping single-tone recovery, cold removal and ordinary loss fixed. The population generator includes both pump sidebands and the retained signed channels of Eq.~\eqref{eq:V_signed_source_rate} within the leading-order weak-conversion description. These channels change the storage occupation and create auxiliary excitations that subsequently decay; coherent conversions leaving the auxiliary unexcited and transitions involving only the auxiliary are not included.

	\begin{figure}[t]
		\centering
		\includegraphics[width=\columnwidth]{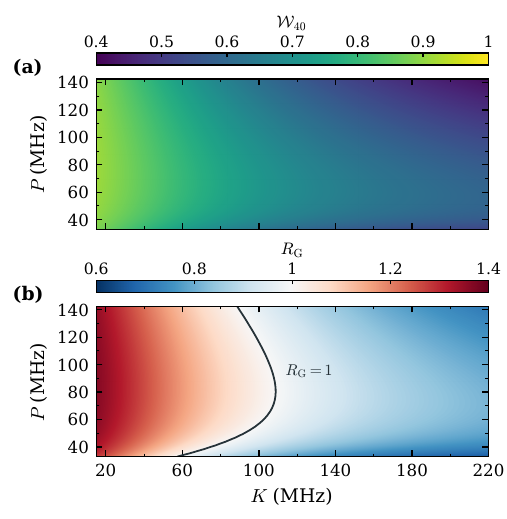}
		\caption{Stationary nonclassicality and loss-estimation performance
			with competing Josephson conversion channels at $M=40$.
			(a) Wigner negativity $\mathcal W_{40}$ relative to the ideal
			Fock state $|40\rangle$. (b) Information ratio $R_{\rm G}$ at
			$\eta=0.90$, relative to the optimized pure single-mode Gaussian
			QFI at the achieved incident mean occupation. The contour
			$R_{\rm G}=1$ separates the regions above and below the Gaussian
			reference. Both panels use the same stationary populations at
			auxiliary frequency $\nu_c=4$ GHz, with the pump tuned to
			$M-2\to M$. The modulation coefficient $P=\delta E_P/h$ and
			linewidth $K=\kappa_c/(2\pi)$ vary; the recovery coefficient
			$c_{39}=10$ and half-width $\delta_\nu=0.4$ MHz, cold removal
			and ordinary loss remain fixed. The source includes both pump
			sidebands and the even-parity channels specified in
			Fig.~\ref{fig:source-selectivity}.}
		\label{fig:Josephson-resource-survival}
	\end{figure}

	A source can maintain the brightness of a field even as it redistributes the population among nearby occupations. Such redistribution modifies the cancellation of the Wigner oscillations of different Fock components and the incident number fluctuations that limit sensing. The mean occupation remains between 38 and 40 photons throughout Fig.~\ref{fig:Josephson-resource-survival}, although the Fano factor ranges from 0.005 to 0.20 and the target fidelity from 0.50 to 0.93.

	Broadening the auxiliary response weakens resonant loading while enhancing far-detuned competing conversions (Fig.~\ref{fig:source-selectivity}). Wigner negativity can remain substantial even after the sensing advantage is lost. At $P_0\simeq110$ MHz, increasing $K$ from 20 to 200 MHz changes the mean occupation by less than one photon and lowers the fidelity from 0.91 to 0.60. The normalized negativity decreases from 0.89 to 0.53, while $R_{\rm G}$ falls from 1.34 to 0.80. All sampled states are Wigner-negative and sub-Poissonian, but only about 40\% of the sampled parameter combinations surpass the Gaussian sensing reference at $\eta=0.90$. The unity contour in Fig.~\ref{fig:Josephson-resource-survival}(b) thus lies within a region of nonclassical states.

	Changing the modulation coefficient instead of the linewidth changes the competition of the source with the other reservoirs. At fixed linewidth and detunings, the pump Fourier coefficients are linear in $P$, so Eq.~\eqref{eq:V_signed_source_rate} gives $g_n^{(p,q)}(P,K)=(P/P_0)^2g_n^{(p,q)}(P_0,K)$. The relative selectivity of the source channels is unchanged. Weak pumping limits the pair supply, whereas strong pumping enhances unwanted departures relative to recovery, cold removal and ordinary loss. This competition explains the curvature of the unity contour: increasing the pump first extends the linewidth range favorable for sensing and then reduces it. The favorable pump coefficients for phase-space nonclassicality and sensing need not coincide. At $K=100$ MHz, the largest sampled $\mathcal W_{40}$ occurs near $P=63$ MHz and the largest sampled $R_{\rm G}$ near $P=82$ MHz; at $P\simeq143$ MHz they fall to 0.62 and 0.96, respectively. The microscopic modulation coefficient thus has a different physical role from the independently adjustable pair-gain coefficient in Fig.~\ref{fig:secIV_maps}.

	The $M=40$ states in Table~\ref{tab:VII_loss} and Fig.~\ref{fig:Josephson-resource-survival} arise from different source prescriptions: the former has independently adjustable pair gain, whereas the latter has useful loading and competing conversions tied to the same modulation coefficient. Their different sensing performance reflects the balance of loading, escape and return that determines the entire stationary distribution.

	\section{Conclusion and outlook}\label{sec:conclusion}

A stationary nonclassical field need not be protected against individual photon losses if the dissipative dynamics can restore its photon statistics. The distinction is between suppressing fluctuations around a mean occupation and confining population to a prescribed number state. Occupation-dependent gain can accomplish the former through its competition with ordinary loss. The latter depends on how population moves through the ladder after leaving the target. Pair injection can carry population past a level at which the pair amplitude vanishes, and a recovery process acting only on the final return step can leave the preceding steps slow. Distributing recovery among these steps addresses a different physical problem from suppressing escape. This distinction also explains why control near a selected occupation may be insufficient at high brightness: renewed gain at distant occupations can sustain another stationary band. Shaping the global gain profile can then restore localization or favor a much brighter number-squeezed field.

The quantum properties of these fields reflect different aspects of their photon statistics. Number squeezing is sufficient to certify entanglement when the field is prepared in one collective mode and the orthogonal mode is in vacuum, with independent mode preparation. The strength of the entanglement and the information carried by transmitted photon counts depend on the distribution of population among individual number states. The Josephson realization illustrates the physical importance of this distinction: changes in the source linewidth can leave substantial Wigner negativity while removing the loss-estimation advantage over optimized pure single-mode Gaussian probes at equal incident energy. Selecting dissipative transitions for a particular quantum task therefore requires more than maintaining brightness or reducing number fluctuations alone.

The emergence of separated stationary bands suggests a way to extend control beyond the stationary regime. By changing the gain and recovery profiles during loading, it may be possible to direct population into a chosen high-occupation band and subsequently confine it there. Whether this can be accomplished efficiently depends on the time needed to cross the intervening occupation regions and on the fluctuations during the preparation. Resolving the relevant transitions in a Josephson circuit and measuring residence and excursion times would test the return mechanism directly, while joint control of the source and reservoir spectra could extend the range of accessible occupations. Overlapping conversion pathways also motivate a treatment retaining their coherent interference. Beyond the number-diagonal dynamics studied here, phase-sensitive reservoirs could generate the coherences needed to explore simultaneous number and quadrature squeezing. Independently engineered collective modes offer a further means of controlling correlations across oscillator networks. The ability to control how excitations move through a driven dissipative system opens possibilities for shaping its quantum fluctuations and correlations while continuously maintaining a highly excited field.

	
	\appendix
	
	\section{Stationary transport and source benchmarks}
	\label{app:bright_broad_data}
    For pair injection and ordinary loss alone, the stationary distribution
    at $\phi_{P,a}=0.233502$ and $\Gamma_2=\kappa$ has $\bar n\simeq87.8$
    and $F\simeq0.231$. The variance is approximately $20.3$. Although small relative to the mean, it reflects a distribution over several Fock levels, with purity $\mathcal P\simeq0.063$.

    The stationary target fidelity of the single-tone $M=40$ reference
    can be understood through Eq.~\eqref{eq:app_escape_return}. The ratio
    $(1-p_{40}^{\rm ss})/p_{40}^{\rm ss}\simeq0.405$ consists of a contribution
    of $0.390$ from excursions initiated by ordinary photon loss and $0.015$
    from excursions initiated by upward recovery. Direct pair escape vanishes
    at the ideal matrix-element zero. The two contributions weight each
    departure rate by its mean return time, so ordinary loss accounts for
    about $96\%$ of the time spent away from the target in this reference state.

    The shape of the gain profile affects both loading and the stationary distribution, even when recovery and removal are held fixed. Replacing the Laguerre source with Eq.~\eqref{eq:secIV_polynomial_gain} at $g_{\rm alt}=0.8$ moves the mean occupation from $38.93$ to $39.63$, closer to the target. The Fano factor decreases from $0.102$ to $0.031$ and the fidelity increases from $0.712$ to $0.848$. The mean first-entry time from vacuum to $n\geq40$ decreases from about $54$ to $21$ in units of $\gamma_0^{-1}$. These gain profiles have different normalizations, as discussed in Sec.~\ref{sec:IV_global_profiles}.

	\section{Occupation-selective rate profiles and numerical methods}
	\label{app:e8_rate_profiles}
	The reference spectrum determines the frequencies addressed by recovery and cold removal, while the independently tuned pair source determines the gain envelope. We express cyclic frequencies in MHz and transition rates in units of $\gamma_0$. Let
	$\epsilon_n=E_n/h$ and $\nu_n=\epsilon_{n+1}-\epsilon_n$. The
	effective storage spectrum is given by Eq.~\eqref{eq:V_diagonal_spectrum}
	with $\nu_a^{(0)}=6485.6317$, $E_{S,0}/h=40000\cos(\pi\,0.459359)$,
	$\phi_{S,a}\simeq0.23350212$ and $\phi_{S,b}\simeq0.30795234$.
	The static participations are held fixed as the target is varied; their
    full numerical values are specified in the accompanying notebooks.
    For a target $M$, the independently selected pair-source participation
    $\phi_M$ determines the matrix-element envelope $w_n(\phi_M)$ in
    Eq.~\eqref{eq:secIV_broad_profile}; the recovery and removal
    frequencies are chosen relative to that target. The single-tone reference
    rates are
	\begin{equation}\label{eq:reference_rates}
		\begin{aligned}
			G_n/\gamma_0&=0.2\,|w_n(\phi_M)|^2,\\
			R_n/\gamma_0&=\frac{10(n+1)/M}{1+[(\nu_n-\nu_{M-1})/0.4]^2},\\
			D_n/\gamma_0&=0.01n+\frac{10n}{M}\mathcal C(\nu_{n-1}),
		\end{aligned}
	\end{equation}
	where $\phi_M$ is the square root of the first positive root of
	$L_M^{(2)}$, $\nu_{\rm edge}=(\nu_{M-1}+\nu_M)/2$, and
	\begin{equation}\label{eq:cold_response}
		\mathcal C(\nu)=\sqrt{\frac{\max[(\nu-6000)
				(\nu_{\rm edge}-\nu),0]}{(\nu_M-6000)(\nu_{\rm edge}-\nu_M)}}.
	\end{equation}
	The cold response is normalized to unity at $\nu_M$ and vanishes outside the band between $6000$ MHz and $\nu_{\rm edge}$. It therefore favors downward transitions above the target whose frequencies lie within this band.
    The expression for $D_n$ applies for $n\geq1$, with $D_0=0$ at vacuum.
    For a finite ladder of $N_{\rm cut}$ Fock levels
    $0,\ldots,N_{\rm cut}-1$, we omit transitions leaving the ladder,
    including the final two upward pair transitions. The mean occupation and
    Fano factor of the localized stationary examples are stable when
    $N_{\rm cut}$ increases from 160 to 256. The larger cutoffs required
    for the occupation-scaling families are specified in
    Appendix~\ref{app:scaling_figures}. Setting $R_n=0$
    removes recovery; setting $\mathcal C=0$ removes cold removal. The other
    rates and the static spectrum remain unchanged in each comparison.
	
	For Figs.~\ref{fig:population_transport} and
	\ref{fig:preparation_metrics}, the column population vector evolves
    as $\boldsymbol p(t)=e^{Lt}\boldsymbol p(0)$, where $L$ is the rate
    generator defined by the population equation. The initial distribution
    is Poissonian with mean $M/2$ and the time mesh has spacing
    $0.5\gamma_0^{-1}$. Increasing the Fock-space cutoff from 192 to 256
    levels changes the populations by less than $10^{-6}$ throughout the
    tested trajectories. The Wigner integrals are evaluated radially from
    the number-diagonal Laguerre representation, with the same radial quadrature applied to the corresponding ideal target
    $|M\rangle$.
	For Fig.~\ref{fig:distributed_recovery}, the coefficients of the
	four-tone profile in Eq.~\eqref{eq:distributed_recovery} are specified
	in Sec.~\ref{sec:IV_distributed_recovery}. For an absorbing set $\mathcal A$ of occupations, the mean first-passage
    times satisfy $(L^{\mathsf T}\boldsymbol T)_j=-1$ for $j\notin\mathcal A$,
    with $T_j=0$ on $\mathcal A$; the initial-distribution average is
    $\sum_j p_j(0)T_j$. Increasing the cutoff from 256 to 384 levels changes
    the first-passage times from $0\leq j\leq42$ by less than
    $10^{-6}\gamma_0^{-1}$ and the population trajectories by less than
    $10^{-6}$ in probability. Refining the
    radial quadrature changes the calculated Wigner negative volumes by
    less than $4\times10^{-4}$. The residence and excursion times reproduce
    the stationary fidelity through Eq.~\eqref{eq:app_escape_return}.

	\section{Exact single-level limits of occupation-selective transport}
	\label{app:one_level_limits}
	For a finite irreducible number ladder, let $T_{j\to M}$ be the mean
	first-passage time to the number state $M$ from $j$. We omit terms
    corresponding to absent departure channels at the boundaries. The stationary
	occupation obeys the exact escape--return identity
	\begin{equation}\label{eq:app_escape_return}
		\frac{1-p_M^{\rm ss}}{p_M^{\rm ss}}=
		G_M T_{M+2\to M}+R_M T_{M+1\to M}+D_M T_{M-1\to M}.
	\end{equation}
	To obtain this relation, write the total departure rate as
    $\Gamma_M^{\rm out}=G_M+R_M+D_M$. The mean residence is $1/\Gamma_M^{\rm out}$ and the
    mean duration of an excursion is the average of $T_{j\to M}$ weighted
    by the corresponding departure probabilities $G_M/\Gamma_M^{\rm out}$,
    $R_M/\Gamma_M^{\rm out}$ and $D_M/\Gamma_M^{\rm out}$. The stationary fidelity is the
    mean residence divided by the mean cycle duration. This derivation
    assumes finite mean return times. First arrival from vacuum measures
    a different part of the transport and does not determine the stationary
    mixing time.
	
	The stationary cut immediately below $M\ge2$ yields
	$D_Mp_M=(R_{M-1}+G_{M-1})p_{M-1}+G_{M-2}p_{M-2}$.
	The two-photon bypass from $M-1$ crosses this cut and contributes to
    the upward current across it. Defining
    $C_M=\max\{R_{M-1}+G_{M-1},G_{M-2}\}$, that current is at
    most $C_M(1-p_M)$ by positivity and normalization. Hence
	\begin{equation}\label{eq:app_fock_bound}
		p_M^{\rm ss}\le \frac{C_M}{C_M+D_M}.
	\end{equation}
	If the near-target supply remains bounded while $D_M\propto M$,
	this gives $p_M=O(M^{-1})$ or less. It limits fidelity to one Fock
	level, not the existence of bright number-squeezed mixtures.

	\section{Smooth-rate large-occupation approximation}
	\label{app:smooth_largeM}
	
	For a family of number-resolved jump processes with rates
	$G_n=M g(n/M)$, $R_n=M r(n/M)$ and $D_n=M d(n/M)$,
	assume that the functions $g,r,d$ are smooth near a unique stable,
	interior drift fixed point $x_*$. Write
	$v(x)=2g(x)+r(x)-d(x)$ and $b(x)=4g(x)+r(x)+d(x)$.
	The fixed point satisfies $v(x_*)=0$ and $v'(x_*)<0$.
	Expanding the drift and jump variance around this point, with
	$N=Mx_*+\sqrt M\,\xi$, gives an Ornstein--Uhlenbeck
	approximation for the leading occupation fluctuations \cite{VanKampen2007},
	\begin{equation*}
		\frac{d}{dt}\langle\xi^2\rangle
		=2v'(x_*)\langle\xi^2\rangle+b(x_*)+O(M^{-1/2}).
	\end{equation*}
	Consequently, provided the stationary distribution is concentrated
	in the smooth fixed-point neighborhood and boundary effects are
	asymptotically negligible,
	\begin{equation}\label{eq:secIII_asymptotic_F}
		\bar n\simeq Mx_*,\qquad
		F\simeq \frac{b(x_*)}{-2x_*v'(x_*)}.
	\end{equation}
	The fluctuation scale is set by the competition between the jump noise
    $b(x_*)$ and the restoring slope $-v'(x_*)$. A steeper restoring slope can suppress
    the Fano factor even when individual pair events introduce substantial
    fluctuations. This large-$M$ limit describes fluctuations within a single populated region of a smooth-rate family. Redistribution between separated bands requires the global rate profile, and retuning a finite sequence of targets does not establish the same asymptotic limit for a fixed circuit.

	\section{Josephson matrix elements and finite-band pair injection}
	\label{app:josephson_filter}
	
	For a single oscillator and integer $d\geq0$,
	\begin{equation}\label{eq:app_josephson_identity}
		\langle n+d|e^{i\phi(a+a^\dagger)}|n\rangle
		=e^{-\phi^2/2}(i\phi)^d\sqrt{\frac{n!}{(n+d)!}}
		L_n^{(d)}(\phi^2).
	\end{equation}
	Because the signal and pair-auxiliary phase operators commute,
	this identity yields for the symmetric driven cosine
	\begin{equation*}
		\begin{aligned}
			&{}_{a,c}\langle n+2,2|\cos\Phi_P|n,0\rangle_{a,c}\\
			&\quad=e^{-(\phi_{P,a}^2+\phi_{P,c}^2)/2}
			\frac{\phi_{P,a}^2\phi_{P,c}^2}{\sqrt2}
			\sqrt{\frac{n!}{(n+2)!}}L_n^{(2)}(\phi_{P,a}^2)\\
			&\quad=\frac{e^{-(\phi_{P,a}^2+\phi_{P,c}^2)/2}
				\phi_{P,a}^2\phi_{P,c}^2}{2}\,w_n(\phi_{P,a}).
		\end{aligned}
	\end{equation*}
	The sign arising from the pumped $1-\cos\Phi_P$ can be absorbed into
    the coupling phase. The occupation-independent prefactor fixes the
    conversion scale together with the modulation amplitude and dressing;
    the Laguerre factor fixes the occupation dependence and its zeros.
	
	A two-excitation auxiliary has a total population decay rate
	$2\kappa_c$ under single-photon damping $\kappa_c\mathcal D[c]$.
	In the weak-coupling, unsaturated limit, elimination of the weakly populated intermediate state yields the
    Lorentzian filter in Eq.~\eqref{eq:V_filtered_pair}.
	With cyclic transition frequencies $\nu_n=(E_{n+1}-E_n)/h$,
	the angular detuning of the $n\to n+2$ channel is
	$\Delta_n=(E_{n+2}-E_n)/\hbar+2\omega_c-\Omega_P$.
	When the pump is tuned to the loading transition
	$M-2\to M$, as in the source-selectivity calculation, this becomes
	$\Delta_n=2\pi(\nu_n+\nu_{n+1}-\nu_{M-2}-\nu_{M-1})$.
	The resonance is determined by the transition energy, independently of the nonzero loading matrix element at $M-2$. Taking the auxiliary response to be flat across the populated transitions isolates the occupation dependence of $w_n$ in the effective stationary examples. With finite bandwidth, the detuning factor modifies this envelope, and additional conversions can compete with pair loading (Sec.~\ref{sec:josephson_source}).

	\section{Auxiliary response and resolved transition rates}
	\label{app:auxiliary_rate_bridge}
	
	The representative source Hamiltonian in Eq.~\eqref{eq:secII_source}
	couples each signal transition to an auxiliary operator. In the
	weak-conversion, rapidly resetting regime, auxiliary elimination yields
	rates proportional to the corresponding coupling amplitude squared
	and the auxiliary's correlation spectrum:
	\begin{equation}\label{eq:secII_source_rate_bridge}
		\begin{aligned}
			G_n&\simeq |\lambda_n|^2S_{2c}^{\rm aux}(\Delta^P_n),\\
			R_n&\simeq |\xi_n|^2S_r^{\rm aux}(\Delta^R_n),
		\end{aligned}
	\end{equation}
	where
	\begin{align*}
		\Delta^P_n&=\Omega_P-\frac{E_{n+2}-E_n}{\hbar}-2\omega_c,\\
		\Delta^R_n&=\Omega_R-\frac{E_{n+1}-E_n}{\hbar}-\omega_r.
	\end{align*}
	These angular detunings are defined as drive minus transition frequency, so $\Delta_n^P=-\Delta_n$ in Eq.~\eqref{eq:V_filtered_pair}. Here the auxiliary frequencies are $\omega_c$ and $\omega_r$, with
	$S_X^{\rm aux}(\Delta)=2\operatorname{Re}\int_0^\infty
	\!dt\,e^{i\Delta t}\langle X(t)X^\dagger(0)\rangle$
	the correlation spectrum in the auxiliary's freely rotating frame.
	The pair-channel spectrum $S_{2c}^{\rm aux}$ refers to the normalized
    auxiliary operator $X=c^2/\sqrt2$, while $S_r^{\rm aux}$ refers to $X=r$.
	The normalization of $S_X^{\rm aux}$ can alternatively be absorbed into
	the conversion amplitudes.
	
	Auxiliary damping and reservoir correlations determine the spectral response and thereby relate the rates of neighboring transitions. The
	natural downward loss contribution is $D_n^{\rm nat}=\kappa n$;
	a passive cold environment may add a spectrally resolved downward rate.
	Independent jumps follow when environmental correlations decay rapidly
    compared with the reduced-dynamics timescale and cross terms between
    distinct Bohr or pump-shifted transition frequencies can be neglected. Nearly degenerate
	or drive-mixed pathways must be retained together when this separation
	fails.

	\section{Gaussian reference and counting resolution for loss sensing}
	\label{app:loss_sensing}

	The Gaussian reference is a pure single-mode displaced squeezed state
    $D(\alpha)S(r)|0\rangle$, where $D(\alpha)$ displaces the mode
    by $\alpha$ and $S(r)$ squeezes it with real parameter $r$. Its
    fixed incident mean occupation $\mu=N_c+N_s$ is divided between
    squeezing, $N_s=\sinh^2r$, and displacement, $N_c=|\alpha|^2$. The displacement is aligned with
	the squeezed quadrature. For intensity transmission $T$, the output
	quadrature variances and Gaussian output purity are
	\begin{equation*}
		v_\pm=\frac{1-T+Te^{\pm2r}}2,\qquad
		\mathcal P_{\rm G}(T)=(2\sqrt{v_-v_+})^{-1}.
	\end{equation*}
	Primes below denote derivatives with respect to $T$. The full
	one-mode Gaussian QFI for the loss parameter \cite{Pinel2013} is
	\begin{equation}\label{eq:gaussian_loss_qfi}
		\begin{aligned}
			\mathcal F_{Q,{\rm G}}^{(T)}={}&
			\frac{(v_-'/v_-)^2+(v_+'/v_+)^2}{2(1+\mathcal P_{\rm G}^2)}
			+\frac{2(\mathcal P_{\rm G}')^2}{1-\mathcal P_{\rm G}^4}\\
			&+\frac{N_c}{2Tv_-},
		\end{aligned}
	\end{equation}
	interpreted by continuity at the coherent-state limit. At each
	$T$, it is optimized over $0\leq N_s\leq\mu$, including both
	endpoints. For a sample $\eta$ and known downstream transmission
	$\tau$, the actual sample-parameter QFI is
	$\mathcal F_Q^{(\eta)}=\tau^2\mathcal F_Q^{(T)}$ at
	$T=\eta\tau$, and the same chain rule applies to the counting FI.
	
	For number counting, define the binomially thinned probabilities
	$q_k(T)$ by Eq.~\eqref{eq:VII_thinning}. A receiver that resolves counts
	$0,\ldots,k_{\max}$ and places all larger counts in one overflow outcome
	has probabilities $q_0,\ldots,q_{k_{\max}},q_{>k_{\max}}$, with
	$q_{>k_{\max}}=1-\sum_{k=0}^{k_{\max}}q_k$. The Fisher information is the sum of the
    resolved contributions $(\partial_\eta q_k)^2/q_k$ and the overflow
    contribution $(\partial_\eta q_{>k_{\max}})^2/q_{>k_{\max}}$. Although counts above the resolution limit cannot be distinguished individually, their total probability still carries information about transmission.
	
	To quantify the required resolution, let $k_{\rm adv}$ be the
	smallest resolved count $k_{\max}$ for which the coarse-grained photon-counting
	Fisher information exceeds the optimized equal-energy pure single-mode
	Gaussian QFI. We also define $k_{99}$ as the smallest $k_{\max}$ retaining at
	least 99\% of the ideal photon-counting information. Table~\ref{tab:app_pnr_resolution} reports these thresholds, with the overflow outcome retained, for the two stationary probes with ideal Gaussian-relative advantage.
	\begin{table}[t]
		\caption{Photon-count resolution for the $M=10$ and $20$ stationary
            probes at sample transmissivity $\eta$ and unit receiver efficiency.
            Counts $0,\ldots,k_{\max}$ are resolved individually; larger outcomes form
            one overflow bin. $k_{\rm adv}$ is the smallest $k_{\max}$ exceeding the
            equal-energy optimized pure single-mode Gaussian QFI; $k_{99}$ is
            the smallest $k_{\max}$ retaining at least 99\% of ideal counting information.}
		\label{tab:app_pnr_resolution}
		\begin{ruledtabular}
			\begin{tabular}{ccccc}
				$\eta$ & \multicolumn{2}{c}{$M=10$} & \multicolumn{2}{c}{$M=20$}\\
				& $k_{\rm adv}$ & $k_{99}$ & $k_{\rm adv}$ & $k_{99}$\\
				\hline
				0.50 & 5 & 7 & 10 & 13\\
				0.70 & 6 & 9 & 14 & 17\\
				0.90 & 8 & 9 & 17 & 19\\
				0.95 & 9 & 9 & 18 & 19
			\end{tabular}
		\end{ruledtabular}
	\end{table}
	
	Across the broader interval $0.42\leq\eta\leq0.97$, the thresholds
	$k_{\rm adv}$ range from 4 to 9 for $M=10$ and from 9 to 19 for
	$M=20$. For an independently calibrated downstream transmissivity
	$\tau=0.90$ at sample transmissivity $\eta=0.90$, the corresponding
	thresholds are $k_{\rm adv}=7$ and $16$. At $\eta=\tau=0.90$, the Fisher informations for $M=10,20,40$ are
    approximately $51.0$, $94.5$ and $146.6$, with Gaussian-relative ratios
    $1.50$, $1.28$ and $0.94$. The transmitted-count distribution determines how much resolution is needed: for $M=40$ at these conditions, resolving only through $20$ retains about $0.48\%$ of the ideal counting information, whereas resolving through $40$ retains essentially all. The relevant counts thus depend on the incident occupation as well as the sample and receiver transmissivities.

    For displacement estimation, Eq.~\eqref{eq:VII_disp_qfi} is evaluated
    using the incident stationary populations, before attenuation. The
    metrological powers for $M=10,20,40$ are approximately $9.6$, $17.9$
    and $26.7$, respectively.

    \section{Recovery-bandwidth dependence of collective-mode entanglement}
    \label{app:entanglement_width}
\begin{figure}[t]
        \centering
        \includegraphics[width=\columnwidth]{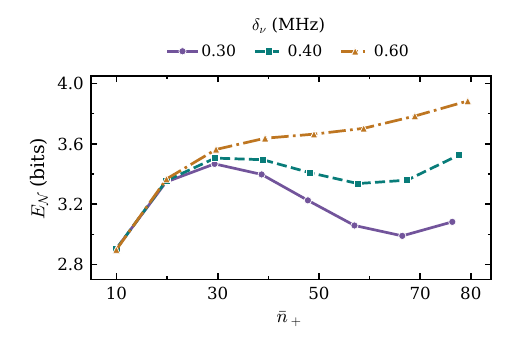}
        \caption{Logarithmic negativity of the physical oscillator pair versus
            achieved symmetric-mode mean occupation $\bar n_+$, with the
            antisymmetric mode in vacuum. The recovery half-width $\delta_\nu$
            is varied at fixed $\Gamma_2/\gamma_0=0.20$. Markers denote separately
            retuned targets $M=10,20,\ldots,80$; lines connect the sampled states.}
        \label{fig:app_widths}
    \end{figure}

    The plateau in logarithmic negativity in Fig.~\ref{fig:ideal_entanglement} reflects the photon statistics of the symmetric mode rather than an intrinsic limit imposed by brightness. Changing the recovery bandwidth modifies the stationary distribution entering the normal-mode transformation. The three bandwidths in Fig.~\ref{fig:app_widths} yield nearly the same entanglement at small occupations, but the differences grow as the target increases. At $M=80$, increasing $\delta_\nu$ from $0.30$ to $0.60$ MHz raises the logarithmic negativity from $3.08$ to $3.88$ bits while the mean occupation changes from about 76 to 79 photons. Each curve corresponds to separately retuned targets at fixed bandwidth.

    \begin{figure}[t]
        \centering
        \includegraphics[width=\columnwidth]{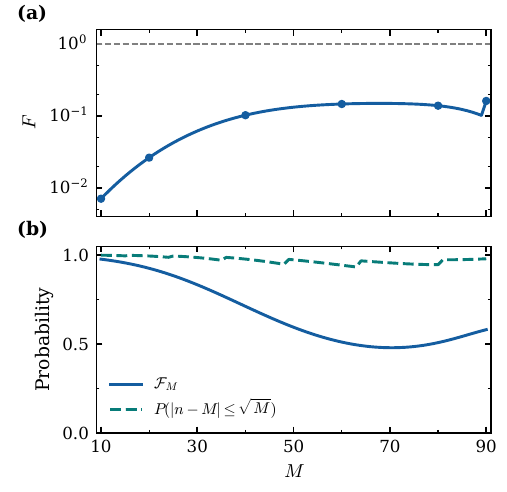}
        \caption{Reference stationary states for separately retuned targets
            $10\leq M\leq90$. (a) Fano factor $F$; the dashed line is the
            Poissonian reference $F=1$. (b) Fock-state fidelity $\mathcal F_M$
            and total stationary probability $\Pr(|N-M|\leq\sqrt M)$, written as $P(|n-M|\leq\sqrt M)$ in the legend.
            All displayed targets satisfy the localization
            criterion specified in the text.}
        \label{fig:secIV_reference_scaling}
    \end{figure}
    \section{Reference and profile-dependent occupation scaling}\label{app:scaling_figures}
    The rate profiles are retuned at each target $M$ according to
    Appendix~\ref{app:e8_rate_profiles}. The scaling calculations were
    checked using Fock cutoffs of 768 and 1536 to include remote bands.
    To distinguish concentration in
    the vicinity of $M$ from population of a single level, we use the
    window probability $\Pr(|N-M|\leq\sqrt M)=\sum_{|n-M|\leq\sqrt M}p_n$.
    The half-width $\sqrt M$ is the number standard deviation of a coherent
    field with mean occupation $M$. In Fig.~\ref{fig:secIV_reference_scaling},
    this window retains most of the stationary probability throughout
    the displayed reference family, even where the fidelity drops below
    one half. The Fano factor remains below unity across this range.

\begin{figure}[t]
        \centering
        \includegraphics[width=\columnwidth]{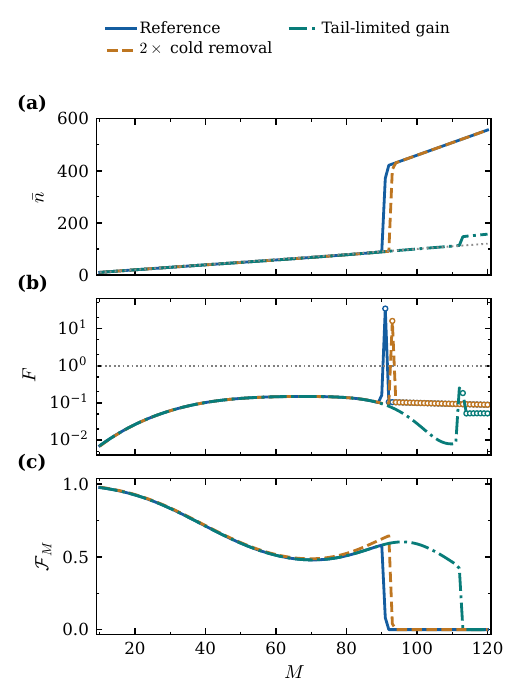}
        \caption{Stationary distributions for $10\leq M\leq120$ under the
            reference rates, doubled cold-removal amplitude at unchanged
            spectral support, and gain-tail suppression according to
            Eq.~\eqref{eq:high_gain_tail}. (a) Achieved mean occupation
            $\bar n$; dotted line denotes $\bar n=M$. (b) Fano factor $F$
            for all states; dotted line denotes $F=1$, and open markers
            denote states outside the target-centered criterion. (c) Fock-state
            fidelity $\mathcal F_M$ for all states. The target is retuned
            separately for each $M$; the gain-tail envelope is an effective
            dissipative profile.}
        \label{fig:secIV_profile_scaling}
    \end{figure}

    Figure~\ref{fig:secIV_profile_scaling} extends this comparison to
    $M=120$ for the reference prescription, doubled cold removal and the
    gain-tail envelope of Eq.~\eqref{eq:high_gain_tail}. We classify a
    stationary distribution as target-centered when both
    $|\bar n/M-1|\leq0.10$ and $\Pr(|N-M|\leq\sqrt M)\geq0.5$.
    These conditions quantify localization around the prescribed target. The corresponding target-centered
    intervals extend through $M=90$, $92$ and $112$, respectively, in
    the sampled families.

    The large number variance during redistribution reflects the separation of the occupied regions, rather than necessarily broad distributions within either region. Its magnitude and the target at which it occurs depend on the rate profiles. In the reference family, $F$ peaks near $35$ at $M=91$ and falls to about $0.11$ at $M=92$, when the remote band dominates. Doubling cold removal shifts the redistribution to $M=93$, whereas suppressing the gain tail shifts it to $M\simeq113$ and reduces the occupations attained in the remote band. These shifts illustrate the control of global localization by the reservoir. Once a single remote band dominates, pronounced number squeezing can coexist with negligible fidelity to the prescribed target.

    \FloatBarrier
	\bibliography{references}
\end{document}